# Rheology and condensed matter aspects of mechanochemical reactions by ball-milling

Tetsuya Yamamoto[a], Koji Kubota[a,b], Julong Jiang[a], Tasuku Nakajima[a,c], Jian Ping Gong[a,c], and Hajime Ito[a,b]

a. Institute for Chemical Reaction Design and Discovery (WPI-ICReDD), Hokkaido University, Sapporo, 001-0021, Japan.

b. Division of Applied Chemistry, Graduate School of Engineering, Hokkaido University, Sapporo 060-8628, Japan.

c. Faculty of Advanced Life Science, Hokkaido University, Sapporo 001-0021, Japan.

E-mail: tyamamoto@icredd.hokudai.ac.jp

Mechanochemical organic synthesis by ball-milling, requiring little or no organic solvent, has attracted attention as an efficient and environmentally-friendly alternative to conventional solution-based organic synthesis. The repertoire of mechanochemical organic synthesis is rapidly expanding, thanks to the efforts of organic chemists. However, the physico-chemical mechanisms behind the efficiency and mechanical acceleration of mechanochemical reactions are only poorly understood. Theoretical approaches may provide mechanistic insight in the above-mentioned features of mechanochemical reactions and to design systems and reagents that maximally take advantage of applied mechanical inputs. We here review recent development of the kinetic theory of mechanochemical reactions, highlighting the difference from reactions in dilute solutions. The integration of rheology to the reaction kinetic theory is a possible approach. We finally discuss the future prospect to establish the kinetic theory of mechanochemical reactions.

Keyword: Interface, rheology, condensed matter, ball-milling

# 1. Introduction

Mechanochemical organic synthesis by ball-milling has attracted growing attention as an efficient, environmentally-friendly alternative to conventional solution-based approaches. In a typical setup, reactants, reagents, and catalysts are loaded into a jar with chemically inert milling balls, typically made of metals or ceramics (Fig. 1**a**), and agitated by shuffling or shaking the jar. Because little or no solvent is added, the compounds remain in their native physical states (such as solids or melts), while being ground and mechanically activated. Organic chemists have used this strategy to broaden the scope of synthetic transformations accessible without bulk solvent.[1-11] More generally, mechanochemical reactions are chemical transformations driven by mechanical energy. In ball milling, collisions with the milling balls, interior jar walls, and neighboring reactant particles impart mechanical force to the solid reactants. Understanding how this force enhances reactivity is essential for designing reactions and selecting operating conditions.

At first glance, it is tempting to assume that mechanical force lowers reaction barriers simply by deforming reactant molecules. Yet, in ball-milling mechanochemistry, the activation mechanism remains unresolved owing to the wide gap in spatial scales between macroscopic particle collisions and molecular events (Fig. 2**a** and **b**). Examining dynamics at intermediate scales offers a promising route to bridge this divide (Fig. 2**c**).

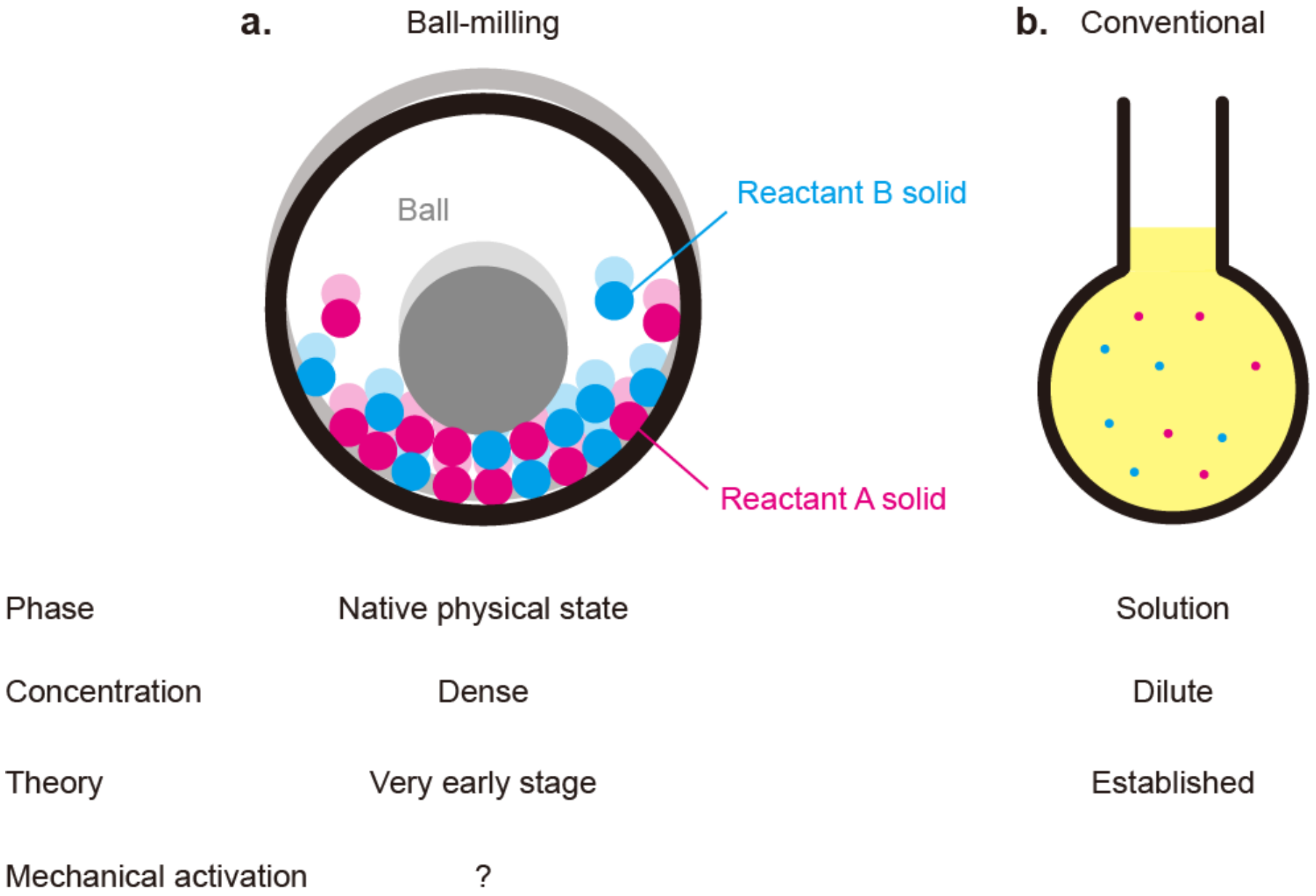

**Figure 1** Difference between mechanochemical reaction by ball-milling (**a**) and conventional solution-based reactions (**b**).

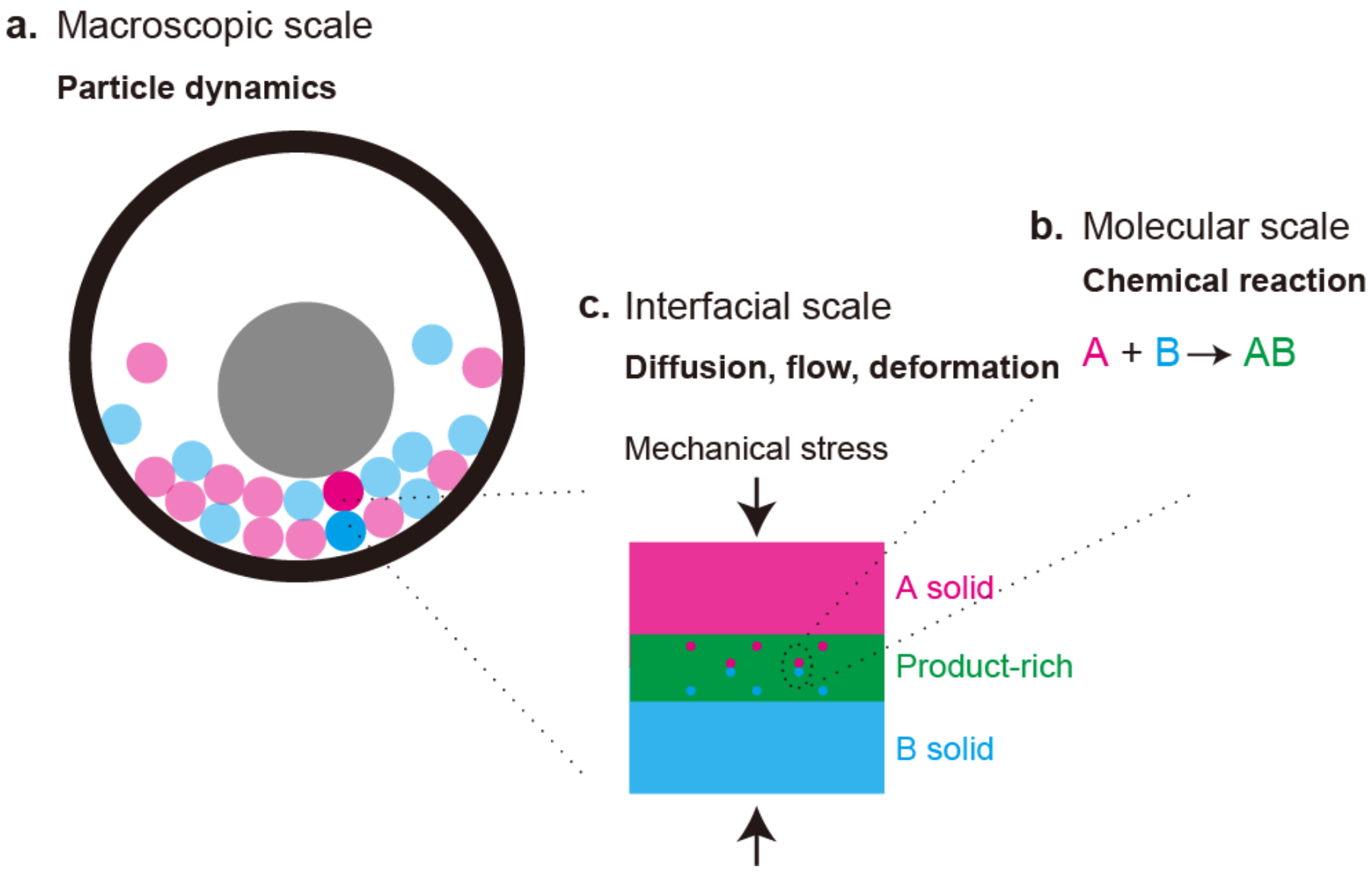

**Figure 2** Dynamics involved in mechanochemical reactions at multi-length and time scales. **a.** In the macroscopic scales, reactant solid particles are mechanically agitated and grinded. **b.** In the molecular scales, reactant molecules are transformed to products. **c.** In the interfacial length scales, molecules are transported by thermal diffusion as well as the flow and deformation driven by applied mechanical stress.

Theoretical approaches are powerful tools for clarifying how mechanical energy governs reactivity. For conventional reactions in dilute solutions or gases, the theoretical framework is well established[12]: quantum chemical calculations yield activation free energies from reactant structures, and transition state theory relates those energies to rate constants for predicting reaction kinetics. These theories have been refined over more than half a century.[13-16] Recent computational advances, including the artificial force induced reaction (AFIR) method,[17] its neural network potential extensions,[18] and virtual ligand strategies[19], enable researchers not only to analyze known reaction mechanism, but also to predict reactions and their rate constants. These predictions can be tested against experimental conversion curves (the fraction of reactants converted to product as a function of time). Although the kinetics of ball-milling mechanochemical reactions have been measured experimentally[20-24], and can differ markedly from solution-phase behavior even for the same reactants,[20] theoretical modeling of ball-milling mechanochemical reactions remain in its infancy.

A major reason for this lag is that mechanochemical reactants and products form condensed matter (solids or melts) with far higher concentrations and lower mobilities than in dilute solution. Consequently, mechanical effects depend on the mechanical properties of the reactants, products, and their mixtures. Drawing on rheology, the discipline centered on material deformation and flow, we developed a theory of mechanochemical reactions by fusing condensed matter physics, rheology, and reaction kinetic, focusing on molecular dynamics at solid–solid interfaces (Fig. 2**c**). Our theory predicts that reaction progress generates a new reactant–product phase at the interface. If this phase is liquid-like, as observed in some experiments,[20] mechanical stress drives mixing flow and relaxes rapidly, requiring mechanochemistry to account for stress-assisted mixing. Conversely, if the phase is solid-like, mechanical stress can deform reactants to lower the activation free energies. Because many relevant materials are viscoelastic, rheological principles provide a practical guide for reaction design.

In this Perspective, we first review theoretical and experimental studies on the kinetics of ball-milling mechanochemical reactions (sec. 2). Because our original papers appeared in physics and rheology journals and relied heavily on mathematics, we present the theory here as graphically as possible to broaden accessibility to readers (secs. 3 and 4). We contrast mechanochemical systems with solution-phase chemistry, and introduce key concepts from condensed matter physics and rheology for mechanochemistry research, and conclude with future prospects for theory in this field (sec. 5).

## 2. Kinetics of mechanochemical reactions by ball-milling

### 2.1 Multiscale dynamics to mechanochemical reaction

The dynamics involved in mechanochemical reactions spans broad range of time and length scales. In the macroscopic length scale, the dynamics of reactant particles and balls is driven by shuffling the jar (Fig. 2**a**). In the physics of granular materials, the dynamics of such systems are often simulated by discrete element method (DEM), with which Newton equations for the particles and balls are numerically solved. This approach was also used in the context of mechanochemistry to estimate parameters relevant to mechanical impact during ball-milling.[25-28] In this approach, the mechanical deformation during collision was calculated by the Heltz’s contact theory[29,30] or its extension to non-linear elasticity,[31] which assumes that particles are elastic solids without fracture. Carta et al. developed a mathematical probabilistic model, which predicts the probability function of mechanical loading by treating the collisions as Poisson process.[32] The probabilistic model was further refined by integrating the increase of particle surface areas by fracture.[33] Both DEM simulations and probabilistic models assume that chemical transformation happens when mechanical loading larger than a threshold is applied to particles.

In the molecular length scale, chemical transformation happens when reactants approach enough (Fig. 2**b**). At a first glance, one may think that applied mechanical force can directly activate the starting materials and thereby decrease the activation energy of reactions.[34]Theoretically, the activation force is calculated by using density functional theory (DFT)-based quantum chemical calculations, in which the work done by displacements[35,36] or externally applied forces on pairs of terminal atoms[37], functional groups[38] or isotropic pressure[39], is taken into account.Indeed, such approach has been used in the context of polymer mechanochemistry, rather than ball-milling condition. The DFT approach assumes the type of applied force and thus is use to study carefully designed systems to apply known force by AFM cantilever[40] or hydrostatic pressure.[41-42] The applicability of this approach to ball-milling condition remains to be elucidated because of the complex geometry of the system. Interestingly, the chemical reaction between fullerene and alkali metal cyanides results in different products between solution and ball-milling conditions.[43] One may think that this selectivity is hallmark of applied force in the ball-milling condition. However, recent computational study suggests that the selectivity can be explained by the difference in the dielectric environment between the solution and ball-milling conditions.[44] Nwoye et al. proposed a hybrid approach, with which the mechanical work done by the collisions of particles, as predicted by Heltz’s contact theory, is used to estimate the mechanical works.[45,46] The dynamics of molecules at intermediate length scales was neglected in this approach, but it may be enough to analyze reactions with one reactant, such as polymerization[47] and/or depolymerization.

Multiple reactants of different chemical species are involved in many chemical reactions. Chemical reactions between two solid reactants start from their interfaces (Fig. 2**c**), however, theoretical researches that study the dynamics of molecules at the interfacial length scales in the context of mechanochemistry are relatively few. Molecular dynamics (MD) simulations showed that plasticity probably plays a key role in the mixing of reactants[48] and that mixing depends on the incident angle of colliding solid particles.[47] It is analogous to earlier simulations, which showed that applied force larger than the critical loading is necessary to adhere solid particles.[50-51] MD simulations are limited to short time scales before chemical reactions occur, but may provide key insight for cases in which reactants form eutectic (or mixed amorphous) before chemical reactions occur.

## 2.2 Experimental measurements on kinetics of binary mechanochemical reaction

The kinetics of mechanochemical reactions was measured by several groups either by time-by-time sampling or in situ. In this section, we mainly review experiments on mechanochemical organic synthesis by non-catalytic binary reactions, $\mathrm{A} + \mathrm{B} \rightarrow \mathrm{C}$ (or $\mathrm{A} + \mathrm{B} \rightarrow \mathrm{C} + \mathrm{solvent}$), see Discussion for other types of mechanochemical reactions. The kinetics measurements of binary reaction between vanillin and barbituric acid (Knoevenagel condensation) by Hutchings et al. highlighted the difference between reactions in (DMSO) solutions and the mechanochemical geometry (with a small volume of water solvent).[20] In solutions, the reaction rate was fastest at the beginning and was decelerated over time because of the reduction of reactants (blue line in Fig. 3). In the mechanochemical geometry, the reaction rate was relatively slow at the beginning and was gradually accelerated over time in the short time scales (induction period, Fig. 3**a**). The acceleration of the reaction stops in the intermediate time scales (reaction period, Fig. 3**b**) and the chemical reaction was then gradually decelerated over time in the long time scales (product period, Fig. 3**c**). We followed ref. 14 for the terminology of these periods. The three-phase sigmoidal kinetics was also observed in mechanochemical reactions of different compounds.[14-16]

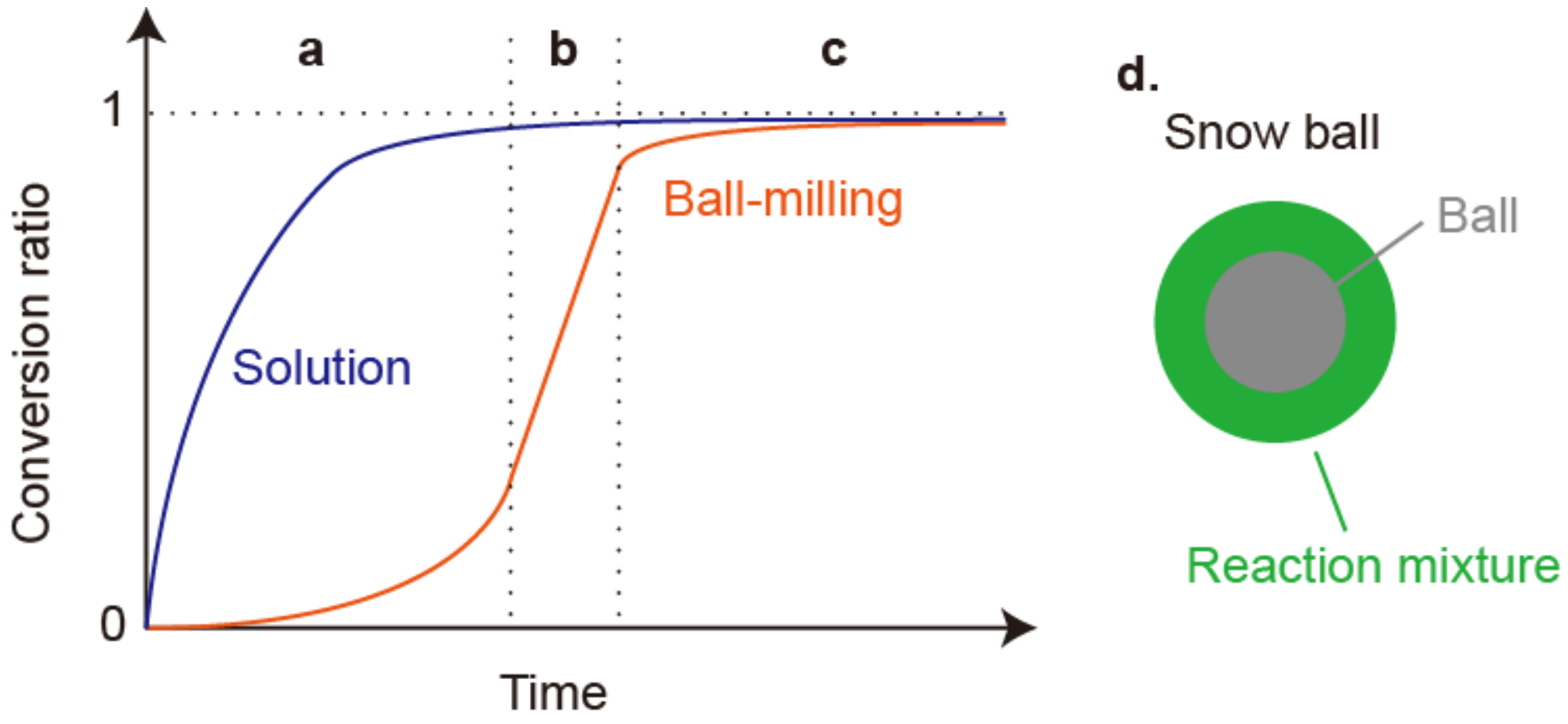

**Figure 3** Example of reaction kinetics in solutions (blue) and ball-milling (orange), shown in ref. 20 (schematic). In the ball-milling geometry, the kinetics is divided into induction (**a**), reaction (**b**), and product (**c**) periods. In the middle of the mechanochemical reaction, the mixture of reactant and products coats the ball, analogous to snow ball. Experiments indicated that the reaction mixtures had non-trivial rheological properties.

Interestingly, in some experiments,[20,52] the grinding of reactant particles by pre-milling did not change the kinetics of mechanochemical reactions, implying that these particles are fractured to the maximal extent in much shorter time scales than reactions. The creation of new surfaces by the fracture of reactant particles probably does not explain the acceleration in the induction period, at least, for these experiments. Hutchings et al. found that the physical form of the reaction mixture, which used to be the solid particles of vanillin and barbituric acids, dramatically changed during reactions to `cohesive rubber-like state’.[20] The physical state of reaction mixture was reported as `liquid state’ by Rothenberg et al.[53] and as `sticky’ by Ardila-Fierro et al.,[52] albeit for mechanochemical reactions of different compounds. The reaction mixture adheres to the surfaces of the ball, likewise a snow ball (Fig. 3**d**). Hutchings et al. concluded that the acceleration of mechanochemical reactions in the induction period results from the dissipation of mechanical energy by the reaction mixture.[20]

The application of mechanical input is a prominent feature of mechanochemical reactions. Julien et al. measured the kinetics of binary reaction between benzil and *ortho*-phenylenediamine and found that the reaction rate in the reaction period increases with increasing the milling frequency.[16] Nwoye et al. developed a reaction system with force sensor at the bases of cylindrical jar and showed that applied force depends non-trivially on milling frequency.[46] Experimental systems that enable us to systematically change and measure applied stress is desirable for our understanding of the action of force on mechanochemical reactions.

The above-mentioned experiments strongly suggest that the characteristic mechanical and thermodynamic properties of reaction mixture is a key factor to understand the kinetics of mechanochemical reaction. Previous theories based on Heltz’s contact theory do not capture the non-trivial mechanical properties of reaction mixture and `snow ball’ geometry of the system. The mechanics of materials that have both aspects of solid and liquid have been studied in rheology. Developing a theory by integrating rheology in the kinetics theory of chemical reactions may open a new avenue to the theoretical researches of mechanochemistry. However, it is not straightforward to capture the essence of the system by theoretical researches without experimental inputs and tests. Making a catalogue by exhaustive experiments on various types of organic synthesis with wide range of experimental conditions is possible, but a general theory can greatly reduce the number of experiments to do. Not just theory, not just experiments, but the interdisciplinary fusion between organic chemists and rheologists is a powerful approach to advance our understanding of the physical chemistry in the kinetics of mechanochemical reaction.

## 3. Condensed phase nature of mechanochemical systems

### 3.1 Molecular diffusion in condensed phase

We consider a binary chemical reaction at the interface between two solid reactants A and B, $\mathrm{A} + \mathrm{B} \rightarrow \mathrm{AB}$. In conventional solution-based reactions, the reactant concentrations are constant because of the fast diffusion of molecules in dilute solutions. However, at the interfacial region between reactant solids in mechanochemical systems, the local concentrations, $c_{\mathrm{A}}(z,t)$ and $c_{\mathrm{B}}(z,t)$, of reactant A and B, can depend on the position $z$ and time $t$. The native reaction rate $\tilde{k}c_{\mathrm{A}}(z,t)c_{\mathrm{B}}(z,t)$ is determined by these local concentrations when the kinetic constant $\tilde{k}$ is given.

In the condensed phase, it is useful to represent the distribution of molecules by the local volume fractions, $\psi_{\mathrm{A}}(z,t)$, $\psi_{\mathrm{B}}(z,t)$, and $\psi_{\mathrm{AB}}(z,t)$, of molecular species A, B, and AB, rather than concentration.[52,53] The volume fraction $\psi_{\mathrm{B}}(z,t)\,(= v_{\mathrm{B}}c_{\mathrm{B}}(z,t))$ is the fraction of volume occupied by reactant B at position $z$ and time $t$, *i.e.* the local concentration $c_{\mathrm{B}}(z,t)$ multiplied by the volume $v_{\mathrm{B}}$ per molecule. In contrast to local concentrations $c_{\mathrm{B}}(z,t)$ that have the unit of inverse volume [$m^{-3}$], volume fractions do not have unit (dimensionless). As an example, the volume fractions at the initial condition, before the chemical reaction starts, are shown in Fig. 5**a**. The kinetic constant $k$ has the unit of inverse time [$s^{-1}$] if we write the reaction rate $k\psi_{\mathrm{A}}(z,t)\psi_{\mathrm{B}}(z,t)$ with volume fractions, $\psi_{\mathrm{A}}(z,t)$ and $\psi_{\mathrm{B}}(z,t)$. The fact that the interfacial region is filled with molecules A, B, and AB is represented by $\psi_{\mathrm{A}}(z,t) + \psi_{\mathrm{B}}(z,t) + \psi_{\mathrm{AB}}(z,t) = 1$ (incompressible condition). This condition implements the condense matter nature of the system, at least, for cases in which volume per molecule done not change significantly by mixing.

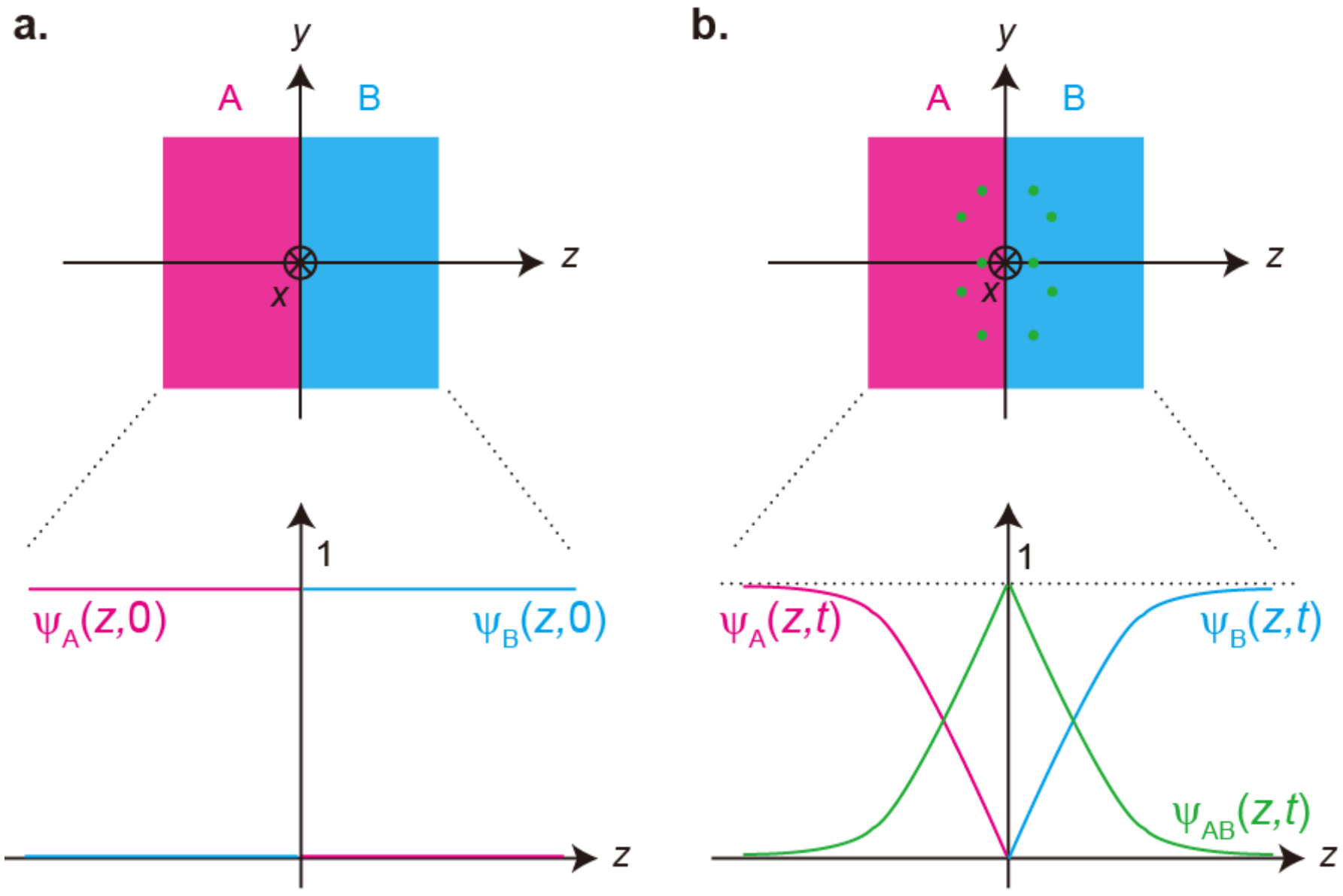

**Figure 5** Volume fraction at the initial condition, $t = 0$, (**a**) and a solution of the regular diffusion equation in the diffusion-limited regime (**b**). The volume fractions of A, B, and AB, $\psi_{\mathrm{A}}(z)$, $\psi_{\mathrm{B}}(z)$, and $\psi_{\mathrm{AB}}(z)$, are shown by the magenta, cyan, and green lines as functions of positions *z*.

Molecular diffusion is most relevant for cases in which chemical reaction is faster than diffusion (diffusion-limited regime). In such cases, chemical reaction occurs as soon as reactant molecules A and B meet, for example, at $z = 0$, and reaction rate is limited by diffusion. The region $z > 0$ is thus occupied only by reactant B and product AB, $\psi_{\mathrm{A}}(z,t) = 0$ for $z > 0$, while the region $z < 0$ is occupied only by reactant A and product AB, $\psi_{\mathrm{B}}(z,t) = 0$ for $z < 0$ (Fig. 5**b**). One may think that the molecular diffusion can be treated by the regular diffusion equation. The regular diffusion equation of reactant B molecules is represented as

$$\frac{d}{dt}\psi_{\mathrm{B}}(z,t) = D_{\mathrm{B}}\frac{\partial^2}{\partial z^2}\psi_{\mathrm{B}}(z,t). \tag{1}$$

by using the diffusion constant $D_{\mathrm{B}}$ that has the unit of [$m^2/s$]. Eq. (1) predicts continuous volume fractions throughout the system (Fig. 5**b**). However, the applicability of eq. (1) is limited to cases in which the volume fraction of reactant B is small, $\psi_{\mathrm{B}}(z,t) \ll 1$. The latter condition is satisfied everywhere in a dilute solution or gas, but not in the reactant solids.

In condensed matters, the diffusion equation of reactant B is represented as[54]

$$\frac{\partial}{\partial t}\psi_{\mathrm{B}}(z,t) = D_{\mathrm{B}}\frac{\partial^2}{\partial z^2}\frac{\Pi(\psi_{\mathrm{B}})v_{\mathrm{B}}}{k_{\mathrm{B}}T}, \tag{2}$$

where $\Pi(\psi_{\mathrm{B}})$ is the osmotic pressure and $k_{\mathrm{B}}T$ is the thermal energy ($k_{\mathrm{B}}$ is the Boltzmann constant and $T$ is the absolute temperature). Here, it is enough to recognize that the physical law that governs mechanochemical reactions can be very different from what you typically learn in undergraduate physical chemistry because of the condensed matter nature of the system, rather than the understanding of equations. The osmotic pressure $\Pi(\psi_{\mathrm{B}})$ can be derived by applying the thermodynamic relationship to the free energy of the system. Eq. (1) is applicable only to a dilute system, $\psi_{\mathrm{B}}(z,t) \ll 1$, in which the osmotic pressure is given by the van’t Hoff’s law, $\Pi(\psi_{\mathrm{B}})v_{\mathrm{B}} = k_{\mathrm{B}}T\psi_{\mathrm{B}}(z,t)$.[17]

## 3.2 Mechanochemical reactions create product-rich phase at interface

The dynamics of molecules involved in the interfacial length scales is diffusion and flow. Diffusion is the relative motion of different molecular species and is driven by osmotic pressure, see eq. (2).[54] Flow is the average motion of molecules and is driven by applied mechanical force.[54] In this section, we discuss molecular diffusion at the interfacial regions by considering the condensed matter nature of the system. This leads to the formation of a new phase rich in product (which we call product-rich phase) at the interfacial region.[56] For simplicity, we here consider the case of the diffusion-limited regime without flow driven by applied mechanical force.

For the reactant B solids to be stable, the temperature at the experiment (indicated by the horizontal broken line in Fig. 6**b**) must be lower than the melting temperature $T_{\mathrm{m}}$ and the volume fraction $\psi_{\mathrm{B}}$ of reactant B must be larger than a threshold value $\psi_{\mathrm{B2}}^{\mathrm{d}}$ (see the region marked by `S’ in Fig. 6**b**). Because of the chemical reaction, product AB is mixed with reactant B at the interfacial region. In this paper, we mainly discuss cases in which product and reactants are immiscible. When the reactant volume fraction $\psi_{\mathrm{B}}$ is smaller than another threshold $\psi_{\mathrm{B1}}^{\mathrm{d}}$, the reactant B becomes other states, such as liquid, via phase transition (see the region marked by `L’ in Fig. 6**b**). The threshold volume fractions, $\psi_{\mathrm{B1}}^{\mathrm{d}}$ and $\psi_{\mathrm{B2}}^{\mathrm{d}}$, shown as a function of temperature are called binodal lines (the black line in Fig. 6**b**). The volume fraction $\psi_{\mathrm{B}}$ cannot take values between $\psi_{\mathrm{B1}}^{\mathrm{d}}$ and $\psi_{\mathrm{B2}}^{\mathrm{d}}$ at the thermodynamic equilibrium because of the instability arising from the liquid-solid phase transition. Even if one set the reactant volume fraction $\psi_{\mathrm{B}}$ to a value between $\psi_{\mathrm{B1}}^{\mathrm{d}}$ and $\psi_{\mathrm{B2}}^{\mathrm{d}}$, the system shows phase separation so that a phase of the reactant volume fraction $\psi_{\mathrm{B1}}^{\mathrm{d}}$ coexists with another phase of the reactant volume fraction $\psi_{\mathrm{B2}}^{\mathrm{d}}$. Indeed, Rothenberg et al. pointed out the importance of the phase transition by mixing already in 2001.[53]

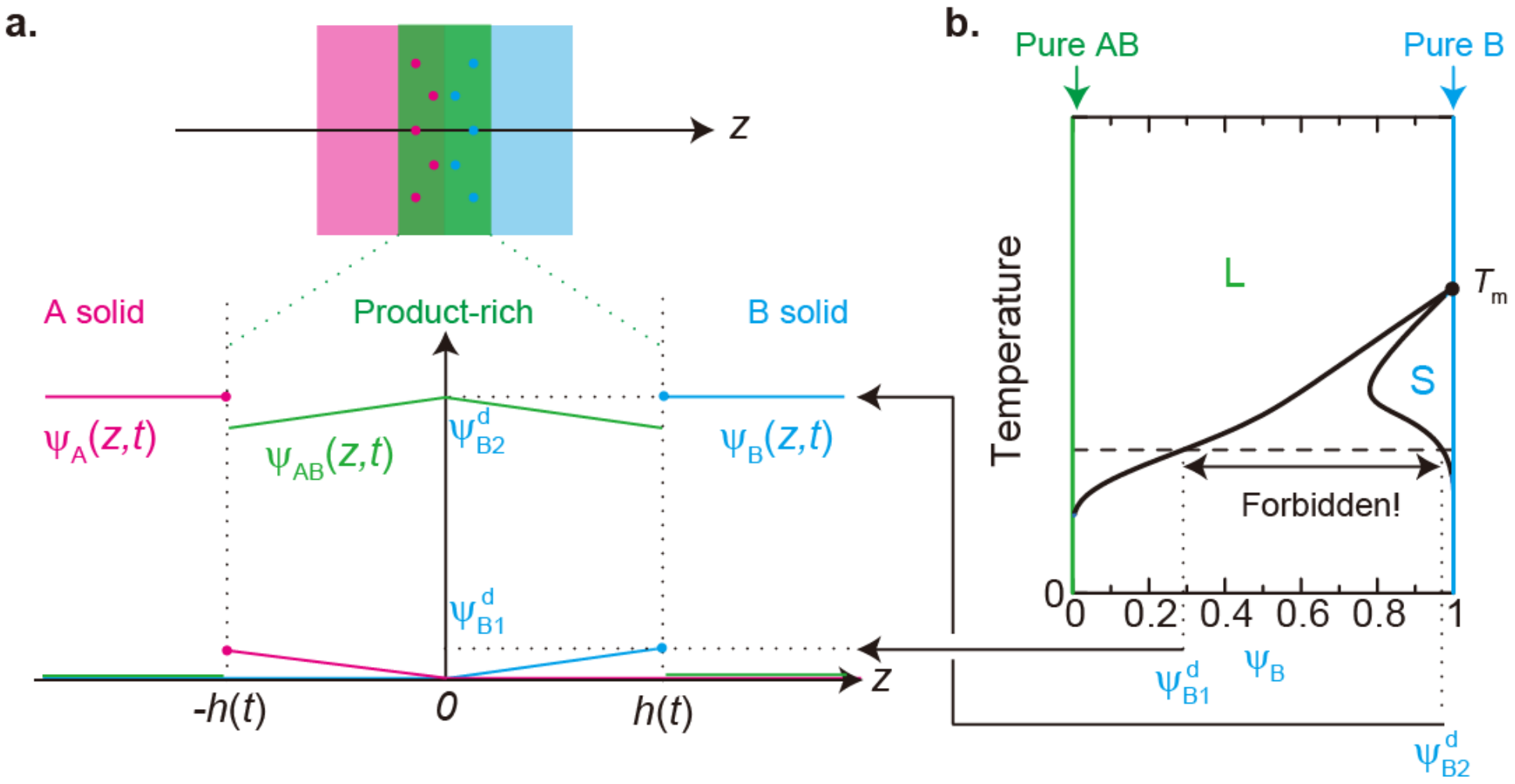

**Figure 6** Volume fractions at interfacial region between solid reactants (**a**) and phase diagram of reactant/product mixture (**b**). The volume fractions of A, B, and AB are shown by the magenta, cyan, and green lines as functions of positions *z*. The jump of the volume fraction of reactant B at $z = h(t)$ corresponds to the miscibility gap of the phase diagram

(**b**). The two volume fractions, $\psi_{\mathrm{B1}}^{\mathrm{d}}$ and $\psi_{\mathrm{B2}}^{\mathrm{d}}$, at the binodal line (black line in **b**) correspond to the volume fractions for the product-rich and solid B sides at $z = h(t)$. $T_{\mathrm{m}}$ is the melting temperature of the reactant B [reproduced from Fig. 2 in ref. 57].

The liquid-solid phase transition can be taken into account in the diffusion equation, eq. (2), via the osmotic pressure $\Pi(\psi_{\mathrm{B}})$. The reactant volume fraction $\psi_{\mathrm{B}}(z, t)$ increases continuously with increasing $z$ in the region of $0 < z < h(t)$ and $z > h(t)$, while it jumps between $\psi_{\mathrm{B1}}^{\mathrm{d}}$ and $\psi_{\mathrm{B2}}^{\mathrm{d}}$ at $z = h(t)$ (Fig. 6**a**). The mathematical rigor of this jump is discussed in sec. S1 in the Supporting Information of ref. 57. The region $z > h(t)$ is identified as the reactant B solid because the reactant volume fraction $\psi_{\mathrm{B}}$ is larger than $\psi_{\mathrm{B2}}^{\mathrm{d}}$. Because the reactant volume fraction $\psi_{\mathrm{B}}$ is smaller than $\psi_{\mathrm{B1}}^{\mathrm{d}}$, the region $0 < z < h(t)$, is identified as a distinct phase, which we call the product-rich phase. Similarly, the region $z < -h(t)$ is identified as the reactant A solid. We identify the region $-h(t) < z < 0$ as the product-rich phase too, although reactant A, instead of reactant B, is dissolved in this region because the major component is the product AB.

In the diffusion-limited regime, chemical reaction occurs as soon as reactant molecules A and B meet. The reaction rate $S(t)$ is thus equal to the flux at $z = 0$,[57]

$$S(t) = -J_{\mathrm{B}} = D_{\mathrm{B}} \frac{\psi_{\mathrm{B1}}^{\mathrm{d}}}{h(t)}. \tag{4}$$

Eq. (4) suggests that the kinetics of the reaction is governed by the thickness $h(t)$ of the product-rich phase. The time evolution of the thickness $h(t)$ is determined by the mass conservation,

$$\left(1 - \psi_{\mathrm{B1}}^{\mathrm{d}}\right) \frac{d}{dt} h(t) = -J_{\mathrm{B}}, \tag{5}$$

Eq. (5) represents the fact that the motion of the interface between the reactant solid and product-rich phases is the result of the reduction of reactant B molecules by the flux $J_{\mathrm{B}}$ or, equivalently, the increase of product AB molecules by the flux $J_{\mathrm{AB}}(= -J_{\mathrm{B}})$ because the region $z > 0$ is filled with reactant B and product AB molecules. Eqs. (4) and (5) are effective for a relatively low temperature, where product molecules do not penetrate in the reactant B solid significantly, $\psi_{\mathrm{B2}}^{\mathrm{d}} \approx 1$, and the volume fraction of reactant dissolved in the product-rich phase is relatively small, $\psi_{\mathrm{B1}}^{\mathrm{d}} \ll 1$. In the latter case, the flux of reactant B molecules is negligible in the reactant B solid and is approximated by vant’ Hoff law in the product-rich phase, see eq. (4). The low temperature approximation is only for simplification and a similar argument is applicable to higher temperature (but lower than $T_{\mathrm{m}}$).[56]

The product-rich phase can be liquid or solid, depending on the thermodynamic properties of product and reactants as well as the temperature. Some experiments showed that the reaction mixture is liquid-like, probably because the product-rich phase was liquid-like.

## 3.3 Reaction in condensed phase

In the reaction-limited regime, molecular diffusion is faster than chemical transformation and thus the volume fraction of reactants is determined by the thermodynamic equilibrium, with which the osmotic pressure is uniform (and thus the flux $J_{\mathrm{B}}$ is zero) (Fig. 7**a**). Chemical reaction decreases reactants A and B, while it increases product AB. When the reactant volume fraction $\psi_{\mathrm{B}}$ in the reactant B solid is reduced to the upper binodal volume fraction $\psi_{\mathrm{B2}}^{\mathrm{r}}$, the product-rich phase forms.[57] The formation of the product-rich phase is thus not specific to the diffusion-limited reaction, but a general feature of chemical reactions in condensed matter. Because of the fast diffusion, both of the reactants A and B are uniformly mixed in the product-rich phase, in contrast to the diffusion-limited regime, in which reactant A molecules do not reach the interface between the product-rich and reactant B solid phases. The binodal volume fractions thus depend on the rate-limiting process and are distinguished by the superscripts `r’ (reaction-limited) and `d’ (diffusion-limited).

Because of the coexistence of product-rich and reactant A/B solid phases, the volume fractions of reactant A and B molecules in the product-rich phase are fixed to the binodal values, $\psi_{\mathrm{A1}}^{\mathrm{r}}$ and $\psi_{\mathrm{B1}}^{\mathrm{r}}$, due to the thermodynamic equilibrium between the three phases.[55] How the volume fraction can be fixed while reactant A and B molecules decrease (and product AB increases) over time by chemical reaction? Instead of the product volume fraction, the thickness $h(t)$ of the product-rich phase increases as[57]

$$(1 - \psi_{\mathrm{A1}} - \psi_{\mathrm{B1}}) \frac{d}{dt} h(t) = S(t). \tag{6}$$

Indeed, the time evolution equation, eq. (6), in the reaction-limited regime (with $\psi_{\mathrm{A1}} = \psi_{\mathrm{A1}}^{\mathrm{r}}$ and $\psi_{\mathrm{B1}} = \psi_{\mathrm{B1}}^{\mathrm{r}}$) is common to that in the diffusion-limited regime (with $\psi_{\mathrm{A1}} = 0$ and $\psi_{\mathrm{B1}} = \psi_{\mathrm{B1}}^{\mathrm{d}}$), eq. (5), if one writes the right side by the reaction rate $S(t)$, simply because both of the equations represent mass conservation.

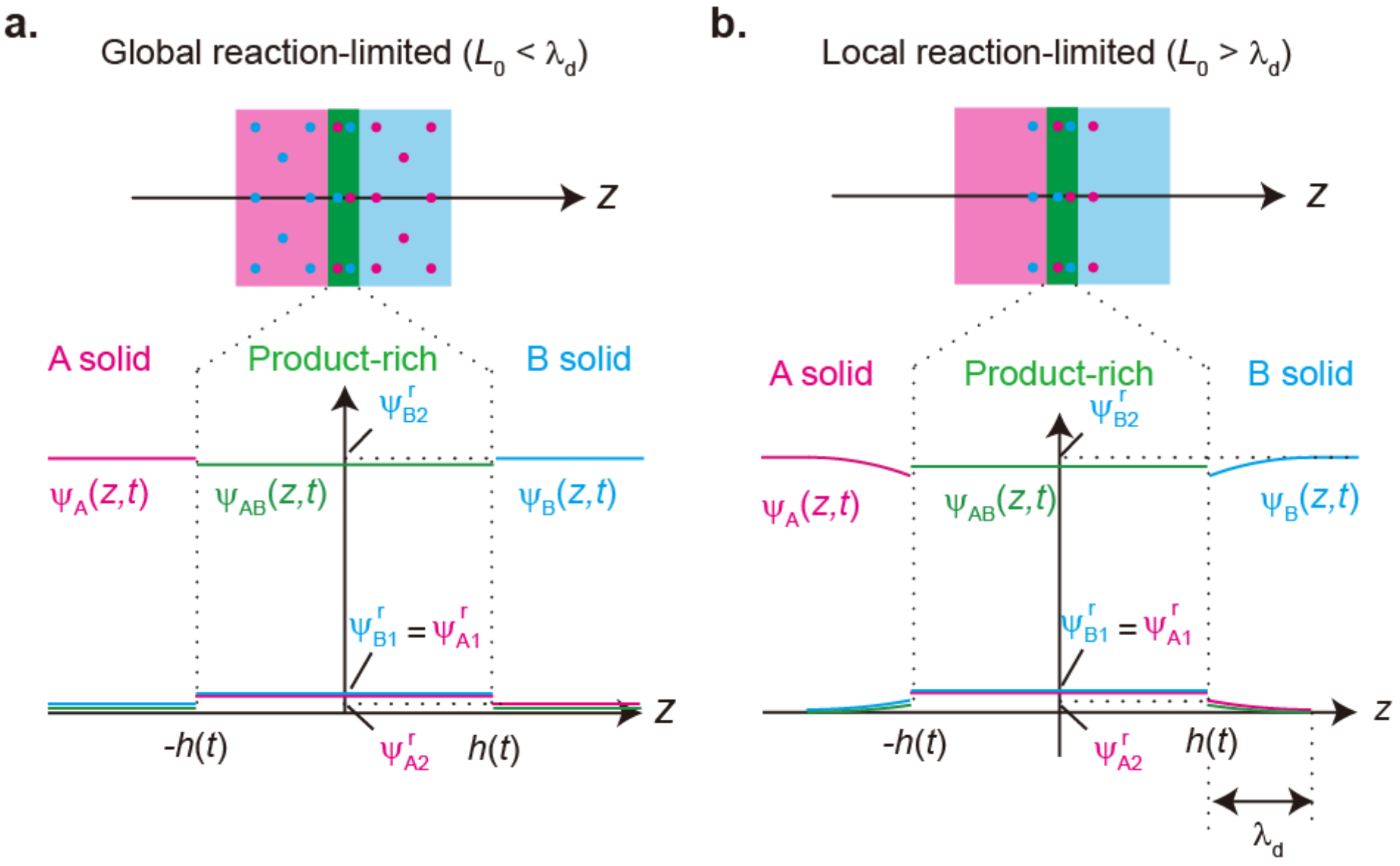

**Figure 7** Volume fraction in the global (**a**) and local (**b**) reaction-limited regime. The volume fractions of A, B, and AB are shown by the magenta, cyan, and green lines as functions of the position *z*. Reactant A and B molecules are distributed both $z > 0$ and $z < 0$ because of the fast diffusion of these molecules in the reaction-limited regime. Reactant A molecules penetrate the entire reactant solid B in **a** and only by the diffusion length $\lambda_{\mathrm{d}}$ in **b** (eq. (7)).

### 3.4 Rate-limiting process of mechanochemical reactions

Identifying the rate-limiting process is the first step to understand the kinetics of chemical reactions. The diffusion length

$$\lambda_{\mathrm{d}} = \sqrt{\frac{D_{\mathrm{A}}}{k}} \tag{7}$$

is an important length scale involved in the determination of rate-limiting process. It is the distance with which a reactant molecule diffuses before it is converted to product by the chemical reaction. In the conventional reactions in dilute solutions, the rate-limiting process is chemical reaction for cases in which the diffusion length $\lambda_{\mathrm{d}}$ is larger than the molecular size, and is diffusion for the other cases.[17]

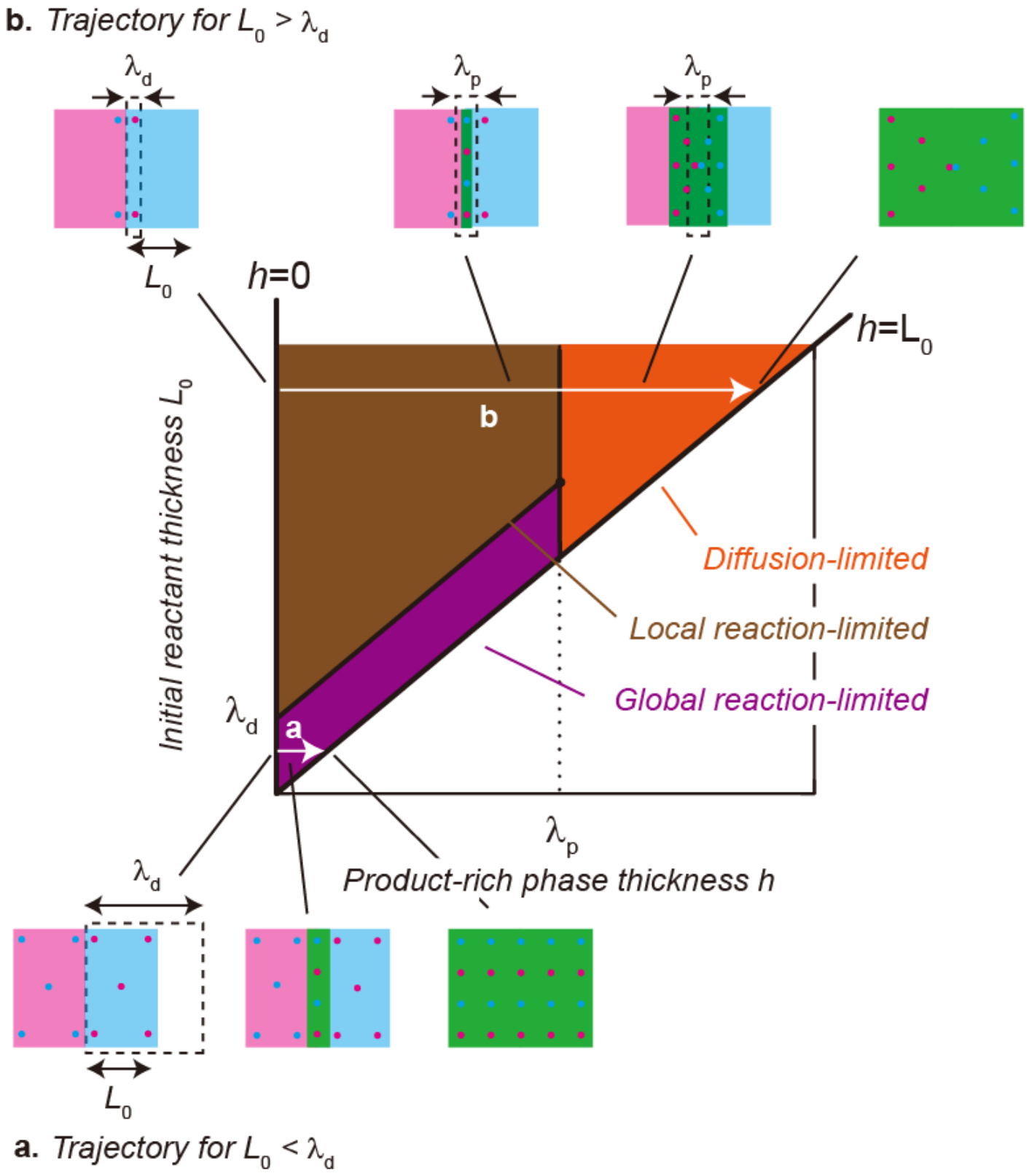

**Figure 8** Regime diagram for rate-limiting process with respect to the initial thickness $L_0$ of reactant solids and the thickness $h$ of the product-rich phase. The global reaction-limited, local reaction-limited, and diffusion-limited regimes are filled with purple, brown, and orange, respectively. The rate-limiting processes are determined by the two characteristic length scales, $\lambda_{\mathrm{d}}$ and $\lambda_{\mathrm{p}}$, given by eqs. (7) and (11). The thickness $h$ of the product-rich phase increases over time, while the system thickness $L_0$ is constant. Two examples of trajectories for $L_0 < \lambda_{\mathrm{d}}$ (**a**) and $L_0 > \lambda_{\mathrm{d}}$ are shown.

In mechanochemical reactions, the diffusion length $\lambda_{\mathrm{p}}$ can be considered as the penetration depth of reactant A molecules into reactant B solids, which are filled with reactant B molecules.[58] If the size $L_0$ of reactant particles is smaller than the diffusion length $\lambda_{\mathrm{d}}$, reactant A molecules penetrate reactant B solid and vice versa before chemical reaction starts (Fig. 8**a**). We call it the *global* reaction-limited regime. The reactant volume fractions are uniform not only in the product-rich phase, but also in the reactant A/B solids, and are determined by the thermodynamic equilibrium between these three phases (Fig. 7**a**). The reaction rate $S(t)$ is thus represented as

$$S(t) = 2k\psi_{\mathrm{A1}}^{\mathrm{r}}\psi_{\mathrm{B1}}^{\mathrm{r}}h(t) + 2k\psi_{\mathrm{A2}}^{\mathrm{r}}\psi_{\mathrm{B2}}^{\mathrm{r}}\left(L_0 - h(t)\right). \tag{8}$$

The first and second terms of eq. (8) are the reaction rate in the product-rich phase (of thickness $2h(t)$) and the reactant solids (of thickness $2(L_0 - h(t))$). $\psi_{\mathrm{A2}}^{\mathrm{r}}$ and $\psi_{\mathrm{B2}}^{\mathrm{r}}$ are the volume fractions of reactants A and B in the reactant solids (Fig. 7**a**).

In the other cases, $L_0 > \lambda_{\mathrm{d}}$, reactant A molecules penetrate reactant B solid only by the diffusion length $\lambda_{\mathrm{d}}$ and vice versa, soon after the two reactant solids interface (Fig. 8**b**). In the short time-scales, where the thickness of the product-rich phase is small, $h(t) \approx 0$, the diffusive of reactant molecules is relatively fast in the product-rich phase, see eq. (4). Therefore, the thermodynamic equilibrium is achieved within the product-rich phase and at the interfaces between this phase and reactant solid at $z = \pm h(t)$, but not within the reactant solids. The volume fractions of reactant molecules A and B are $\psi_{\mathrm{A2}}^{\mathrm{r}}$ and $\psi_{\mathrm{B2}}^{\mathrm{r}}$ at the reactant solid side of the interfaces. The reaction rate is represented as

$$S(t) = 2k\psi_{\mathrm{A1}}^{\mathrm{r}}\psi_{\mathrm{B1}}^{\mathrm{r}}h(t) + 2k\psi_{\mathrm{A2}}^{\mathrm{r}}\psi_{\mathrm{B2}}^{\mathrm{r}}\lambda_{\mathrm{d}} \tag{9}$$

The first and second terms of eq. (9) are the reaction rates in the product-rich phase and reactant solids, respectively. Eq. (9) represents the fact that reactant A molecules penetrate the reactant B solid only by the diffusion length $\lambda_{\mathrm{d}}$ (Fig. 7**b**). We thus call it the *local* reaction-limited regime. This terminology may be more illuminating than `marginal’ regime used in our early papers.

The thickness $h(t)$ of the product-rich phase increases over time because product molecules increase by chemical reaction. The diffusion of reactant molecules in the product-rich phase is thus decelerated over time and eventually limits reaction rate. To discuss the crossover between the local reaction- and diffusion-limited regimes, we introduce the diffusion length $\lambda_{\mathrm{p}}$ for the product-rich phase, where it is estimated by the balance of diffusion and reaction,

$$D_{\mathrm{B}}\frac{\psi_{\mathrm{B1}}^{\mathrm{d}}}{\lambda_{\mathrm{p}}} \approx k\psi_{\mathrm{A1}}^{\mathrm{r}}\psi_{\mathrm{B1}}^{\mathrm{r}}\lambda_{\mathrm{p}}. \tag{10}$$

By solving eq. (10), the diffusion length $\lambda_{\mathrm{p}}$ is derived as

$$\lambda_{\mathrm{p}} \approx \sqrt{\frac{\psi_{\mathrm{B1}}^{\mathrm{d}}}{\psi_{\mathrm{A1}}^{\mathrm{r}} \psi_{\mathrm{B1}}^{\mathrm{r}}}} \sqrt{\frac{D_{\mathrm{B}}}{k}}. \tag{11}$$

In the length scales smaller than $\lambda_{\mathrm{p}}$, the local thermodynamic equilibrium is achieved and the two reactants are mixed. In contrast, for the length scales larger than $\lambda_{\mathrm{p}}$, the product-rich phase is out of equilibrium and only either of reactants exist. The regime of rate-limiting process is thus local reaction-limited for $h(t) < \lambda_{\mathrm{p}}$ and diffusion-limited for $h(t) > \lambda_{\mathrm{p}}$. The reaction rate for the diffusion-limited regime represented as eq. (4).

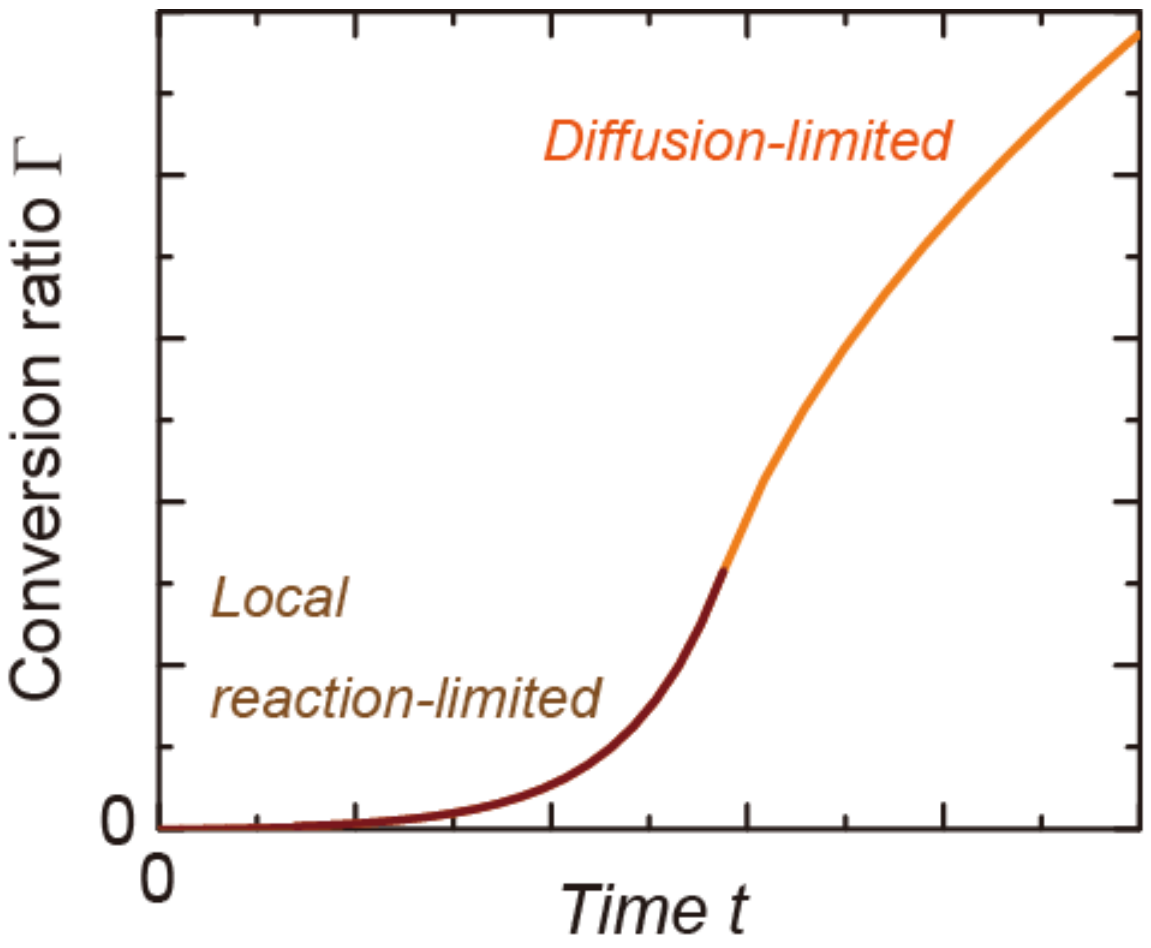

**Figure 9** Time dependence of conversion ratio $\Gamma$ without applied mechanical stress. The conversion ratios in the local reaction-limited and diffusion-limited regimes are shown by the brown and orange lines, respectively. For the case of no applied stress, the thickness $h(t)$ of the product-rich phase is proportional to the conversion ratio $\Gamma$, see eqs. (6) and (12). The kinetics at reaction termination (product period) was omitted.

Experimentally, the conversion ratio

$$\Gamma(t) = \frac{1}{2L} \int_0^t dt' S(t') \tag{12}$$

is measured. For the case of $L_0 > \lambda_{\mathrm{d}}$, the reaction is accelerated over time in the short time scales (local reaction-limited regime, the brown line in Fig. 9).[58] This feature is, at least qualitatively, consistent with some experiments.[20,14-16] In the local reaction-limited regime, chemical reaction occurs mainly in the product-rich phase, while the thickness of this phase increases over time due to the chemical reaction. This positive feedback results in the acceleration of mechanochemical reactions in the short-time scales (Fig. 10**a**). Such acceleration mechanism is elusive in reactions in dilute solutions, reflecting the condensed matter nature of the system. In the longer time scales (diffusion-limited regime), the reaction decelerates over time (the orange line in Fig. 9). In the latter regime, the reaction rate is proportional to the gradient of reactant volume fraction, which decreases with the thickness of the product-rich phase (Fig. 10**b**). This theory explains the three-phase kinetics of mechanochemical reactions by the crossover of rate-limiting processes. Critical experimental tests on this theory may advance our understanding of the kinetics of mechanochemical reactions.

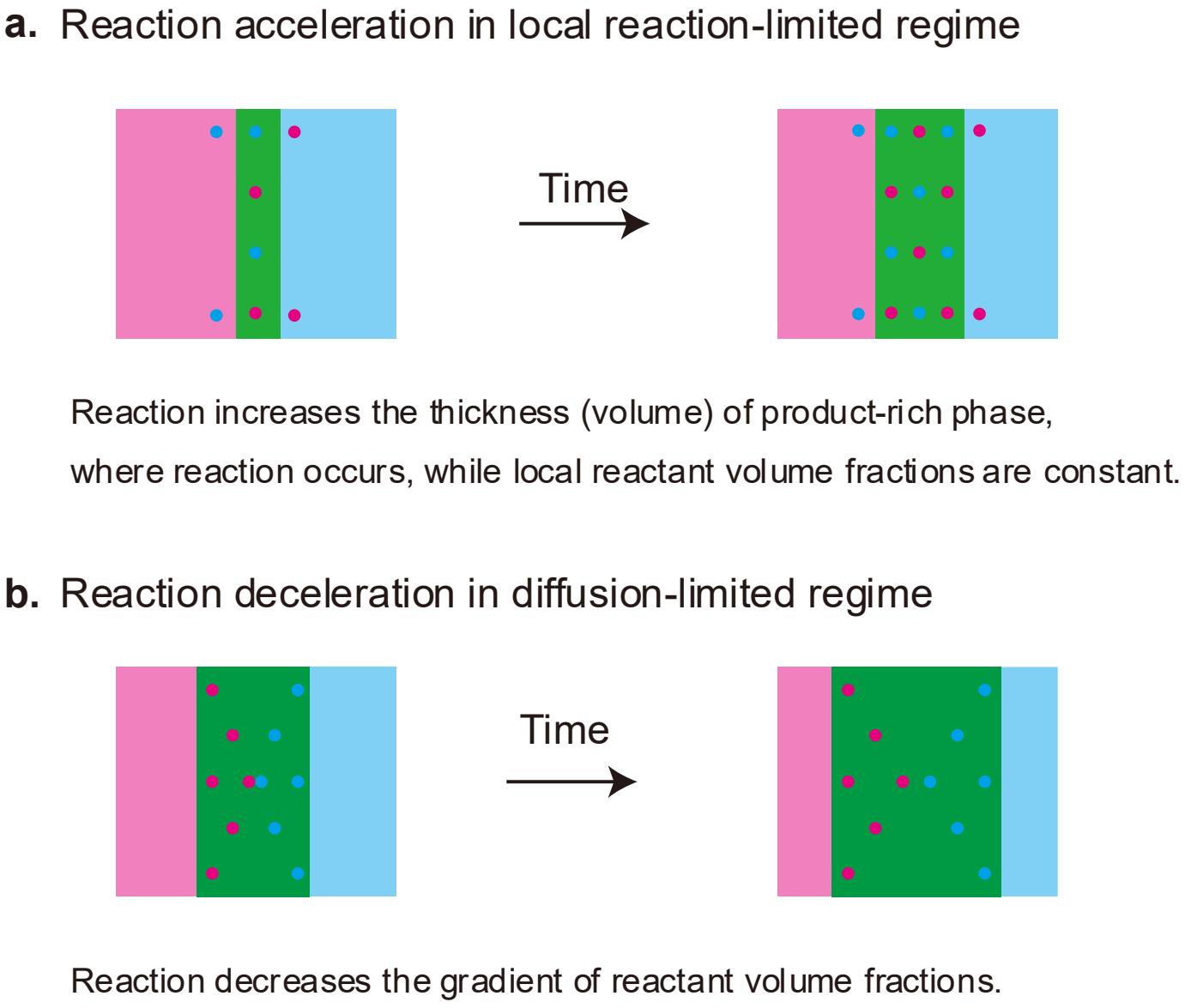

**Figure 10** Mechanism of reaction acceleration in the local reaction-limited regime (**a**) and deceleration in the diffusion-limited regime (**b**).

### 3.5 Termination

In the long time scale, reactant solids become no longer stable because most of the reactant molecules are converted to product. The product-rich phase covers the entire system, $h(t) = L$, and few reactant molecules dissolved in this phase show chemical reaction. The reaction volume fraction $\psi_{\mathrm{B}}$ can decrease over time because reactant molecules are consumed without supply from reactant solids. The reaction decelerates over time because of the expiration of reactant molecules. We leave the quantitative discussion to the Supplementary Information in the original article.[58]

# 4. Rheological approach to mechanochemical reaction

## 4.1 Mechanics of condensed matter – rheology

Mechanical force is applied to the product-rich phase, where mechanochemical reactions occur, due to the mechanical agitation during the ball-milling. How does the kinetics of mechanochemical reactions depend on applied mechanical force? The mechanics of condensed matters, such as the product-rich phase and reactant solids, has been studied in the field of rheology. In this section, we briefly introduce basic concepts in rheology.[54]

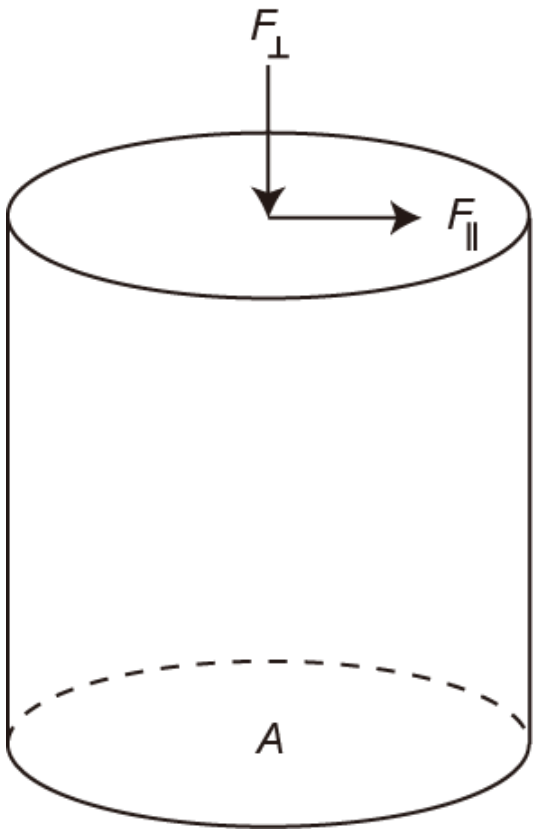

**Figure 11** Mechanical stress. Forces are applied the normal and/or parallel directions, $F_{\perp}$ and $F_{\parallel}$, to a surface with area $A$.

In general, the response of a material on mechanical force $F$ depends on the mechanical property and size of this material. We consider the case in which force is applied to the base surface of a cylindrical material. The number of molecules at the surface is proportional to the surface area $A$. Mechanical force applied per molecules is thus proportional to $F/A$. This quantity $\sigma = F/A$ is called (mechanical) stress. In rheology, mechanical stress, rather than force, is considered because its effect reflects the mechanical properties of the material, but not its size. Mechanical force can be directed in the parallel and/or normal to the base surface, $F_{\parallel}$ and $F_{\perp}$ (Fig. 11). Mechanical stresses due to the parallel and normal forces,

$$\sigma_{\parallel} = \frac{F_{\parallel}}{A} \tag{13}$$

$$\sigma_\perp = \frac{F_\perp}{A} \tag{14}$$

are called shear and normal stresses, respectively. Mechanical stress has the unit of force per unit area [$N/m^2$], or, simply, [Pa] (Pascal), which is identical to the unit of pressure. Indeed, the hydrostatic pressure is one type of the normal stresses.

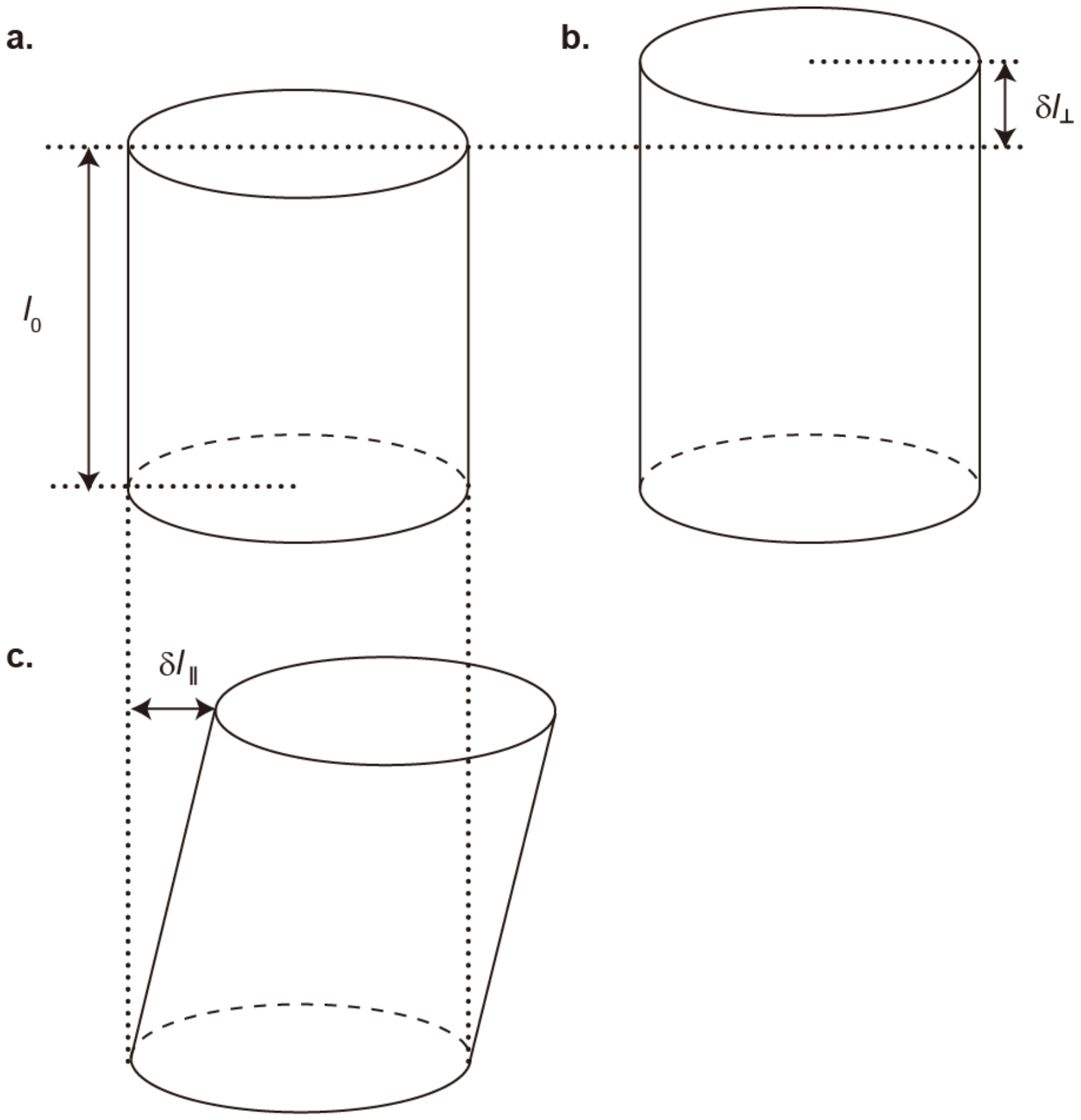

**Figure 12** Deformations represented by strain. Strains represent the deformation of a material from the natural state (**a**) without applied mechanical stress. The displacement of the top surface in the normal to the surface by $\delta l_\perp$ is represented by the normal strain $\epsilon_\perp$ (**a**), while that in the parallel to the surface by $\delta l_\parallel$ is represented by the shear strain $\epsilon_\parallel$ (**b**). The bottom surface is fixed.

Mechanical stress is generated by the deformation and flow of materials. We consider the deformation of a cylindrical material of height $l_0$ stretched to $l_\perp$. The extent of the stretching is represented by the displacement $\delta l \, (= l_\perp - l_0)$ of the upper surface. Because the number of molecules in this material is proportional to the height $l_0$, the extent of the stretching per molecule is proportional to

$$\epsilon_\perp = \frac{\delta l_\perp}{l_0} \tag{15}$$

where it is called normal strain (Fig. 12**a** and **b**). We next displace the upper surface parallel and relative to the lower surface by $l_\parallel$. Such deformation is called (simple) shear. Similarly to the above argument, the shearing per molecule is proportional to

$$\gamma = \frac{\delta l_\parallel}{l_0}, \tag{16}$$

where it is called shear strain (Fig. 12**a** and **c**). In rheology, strains, $\epsilon_\perp$ and $\gamma$, are considered because they do not depend on the size of materials. Strains do not have unit (dimensionless). Eq. (16) is used for a wide range of strains, while eq. (15) is limited to small strain $\delta l_\perp \ll l_0$.

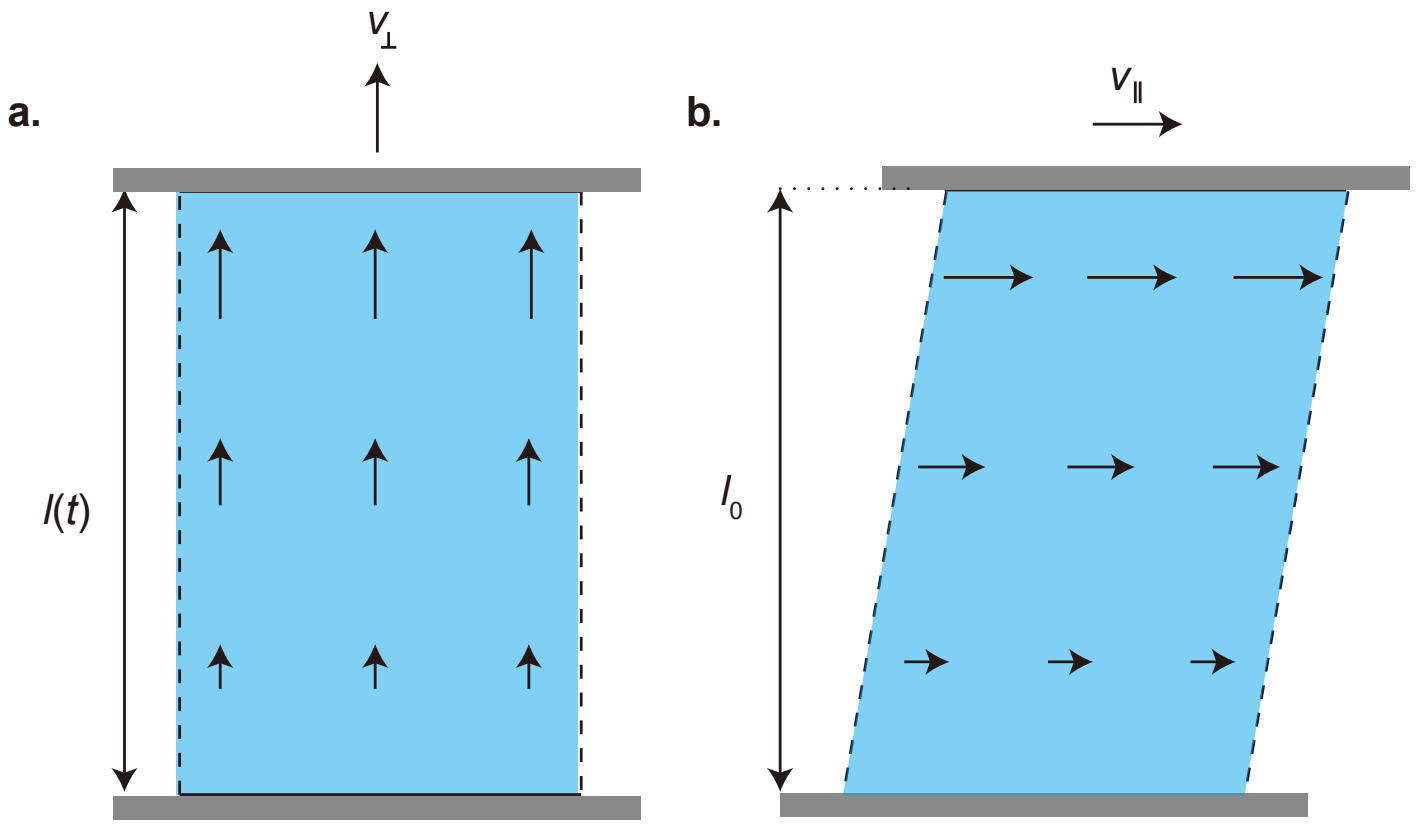

**Figure 13** The extensional (**a**) and shear flows (**b**) represented by strain rate. The top surface is displaced by the speed $v_\perp$ (**a**) and $v_\parallel$ (**b**) in the normal and parallel to the surface. The length and direction of the arrows in the material (filled with blue) represent the magnitude and direction of flows driven by these displacements.

Flow in materials is represented by the time derivatives of the strains (Fig. 13)

$$\dot{\epsilon}_\perp(t) = \frac{d}{dt}\frac{\delta l_\perp(t)}{l_0} = \frac{v_\perp}{l_0} \tag{17}$$

$$\dot{\gamma}(t) = \frac{d}{dt}\frac{\delta l_\parallel(t)}{l_0} = \frac{v_\parallel}{l_0}, \tag{18}$$

where the dots above $\epsilon_\perp$ and $\gamma$ represent the time derivatives of these quantities. $v_\perp$. and $v_\parallel$ are the velocity of the extensional and shear flows, respectively. $\dot{\epsilon}_\perp$ and $\dot{\gamma}$, are normal and shear strain rates, and have the unit of inverse time [$s^{-1}$]. We note that liquid at the boundary flows with the same speed as the solid support (shown by gray slab in Fig. 13); the speed of liquid is zero at the bottom and is $v_\perp$ and $v_\parallel$ in Fig. 13**a** and **b**, respectively (non-slipping boundary condition).

One may notice that the length of materials does not change with the shear flow $v_\parallel$, while it changes with the extensional flow $v_\perp$ (Fig. 13). Indeed, the applicability of eq. (17) that uses the initial length $l_0$ is limited to short time scales, where $\delta l_\perp(t) \ll l_0$. However, eq. (17) can be extended to represent the rate of strain that changes the length of the material from $l(t)$ (instead of $l_0(= l(0))$) to $l(t + \Delta t)$ in time $\Delta t$ as

$$\dot{\epsilon}_\perp(t) = \frac{1}{\Delta t}\frac{l(t + \Delta t) - l(t)}{l(t)} = \frac{1}{l(t)}\frac{dl(t)}{dt}. \tag{19}$$

Indeed, normal strain $\dot{\epsilon}_\perp$ is derived by integrating both sides of eq. (19) with time as

$$\epsilon_\perp(t) = \log\frac{l(t)}{l_0}, \tag{20}$$

where log is the natural logarithm. The strain defined by eq. (20) is called Henchy strain and can be applicable to large deformation of materials. Eq. (20) returns to eq. (15) for small strain, $l(t) - l_0 \ll l_0$.

Mechanical stress generated in a material is represented as a function of strain and strain rate. This functional relationship is called constitutive equation. Rotational rheometers enable us to measure mechanical stress generated in a material by applied shear strain $\gamma$ or strain rate $\dot{\gamma}$. Elastic shear stress $\sigma_\parallel$ is generated due to the deformation of solids by applied shear strain $\gamma$. Releasing the applied shear stress returns the solids to the original state; solids `remember’ the original state. Mechanical energy due to the mechanical work done by applied shear stress is stored in the solids. Such a property of solid materials is called elasticity. Hookean elasticity is the simplest case, where the shear stress is proportional to the applied shear strain,

$$\sigma_\parallel = G\gamma. \tag{21}$$

The coefficient $G$ is called shear modulus, which represents the stiffness of solids and has the unit of [Pa]. Solids showing Hookean elasticity are called Hookean solids. Many solids act as Hookean solids if applied shear strain is small enough.

Viscous shear stress is generated due to the frication of liquids by applied shear strain rate. In contrast to solids, liquids stay as it is even when the applied shear strain rate is released; liquids `forget’ the original state. Mechanical energy due to the mechanical work done by applied shear stress is dissipated. Newtonian viscosity is the simplest case, where the shear stress is proportional to the shear strain rate,

$$\sigma_{\parallel} = \eta\dot{\gamma}. \tag{22}$$

The coefficient $\eta$ is called viscosity, which represents resistance of liquids against flowing and has the unit of [Pa s]. Liquids showing Newtonian viscosity are called Newtonian fluids. Many liquids act as Newtonian fluids if applied strain rate is small enough.

## 4.2 Acceleration of mechanochemical reactions by applied mechanical stress

Experiments suggest that the mixture of reactants and products during mechanochemical reactions shows non-trivial rheology.[20,52,53] This implies that the product-rich phase, which is the mixture of products and reactants, has non-trivial rheology. We thus integrate rheology with the interfacial model introduced in Sec. 3 to study the effects of applied mechanical stress on the kinetics of mechanochemical reactions.

Mechanical stress applied to the product-rich phase and reactant solids results from the collisions of reactant particles with other reactant particles, balls, and jar due to the mechanical agitation in the order of frequency 1-100 Hz.[20-24] Both normal and shear stresses are applied to the product-rich phase due to the collisions in parallel and perpendicular to the axis between colliding objects. These stresses are time dependent and can be larger than the applicability of Hookean elasticity and/or Newtonian viscosity. Mechanical stress can also affect the thermodynamics of the system. The binodal volume fractions, $\psi_{\mathrm{B1}}^{\mathrm{d}}$, $\psi_{\mathrm{B1}}^{\mathrm{r}}$, and $\psi_{\mathrm{B2}}^{\mathrm{r}}$, can depend on applied shear because it changes the boundary condition. The dissipation of mechanical work done by applied mechanical stress can generate heat to increase the temperature of the system.[20]

As a first step, we consider simple cases in which static applied normal stress $\sigma_\perp$ is applied to the product-rich phase that acts as a Newtonian fluid in an isothermal condition.[57-59] The applied normal stress is balanced to the hydrostatic pressure of the product-rich phase. The gradient of the hydrostatic pressure $p(r)$ drives the flow in the product-rich phase in the directions parallel to the interfaces (Fig. 14). The flow field in the product-rich phase is governed by Stokes equation

$$-\frac{\partial}{\partial r}p(r) + \frac{\partial}{\partial z}\sigma_\parallel(r,z) = 0, \tag{23}$$

where $\frac{\partial}{\partial r}$ and $\frac{\partial}{\partial z}$ are the derivatives with respect to parallel and normal to the interfaces.

Eq. (23) represents the fact that the pressure gradient (first term) is balanced to the force (density) generated by viscous shear stress (second term). The relationship between viscous shear stress $\sigma_\parallel$ and share rate $\dot{\gamma}$ for a Newtonian fluid is given by eq. (22). We indeed used so-called lubrication approximation, which is effective to flows in thin liquid films,[55,60] and leave the general form to the standard textbook of fluid mechanics[60,61] and soft matter physics.[54,55]

The applied normal stress pushes molecules in the product-rich phase out from the region between the reactant solids and decrease the thickness $h(t)$ of the product-rich phase (Fig. 15**a**). The flow driven by applied mechanical stress only changes the shape of the product-rich phase. Leaving the derivation to the original paper[57] and standard textbooks of liquid film dynamics[60], we introduce the speed $V(t)$ of the thickness decrease

$$V(t) = \frac{8\pi}{3}\frac{\sigma_\perp}{\eta_{\mathrm{AB}}A_0}h^3(t), \tag{24}$$

where $\eta_{\mathrm{AB}}$ is the viscosity of the product-rich phase and $A_0$ is the area of the interface between the product-rich and reactant solid phases. The time evolution equation, eq. (6), is extended by adding the speed $V(t)$ of the thickness decrease,[58,59]

$$\frac{d}{dt}h(t) = \frac{S(t)}{1 - \psi_{\mathrm{A1}} - \psi_{\mathrm{B1}}} - V(t). \tag{25}$$

Eq. (25) was constructed by taking into account the condensed matter nature of the system (the left side), chemical reaction (the first term of the right side), and flow driven by applied mechanical stress (the second term of the right side).

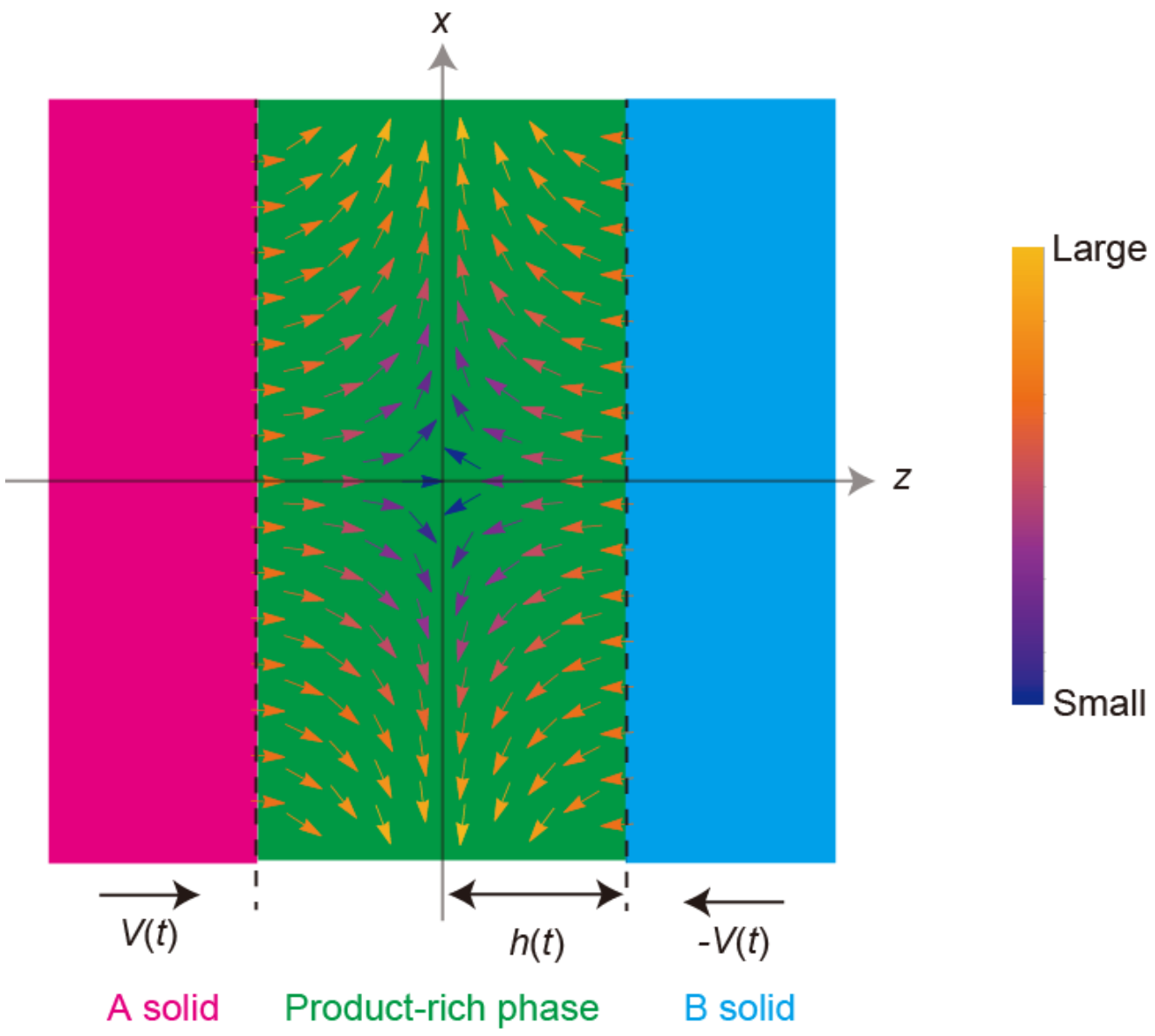

**Figure 14** Flow in the Newtonian product-rich phase by applied mechanical stress. The magnitude and direction of flow are represented by the color (code given at the right bar) and direction of the arrows in the product-rich phase filled with green. The speed of the reactant solids is $V(t)$.

In the reaction-limited regime, the reaction rate is proportional to the local reactant volume fraction (Fig. 16**a**). The kinetics thus does not depend on the shape change of the product-rich phase due to the flow driven by applied mechanical stress (solid lines in Fig. 15**b**). We leave the extension of eqs. (8) and (9) to cases with applied mechanical stress by taking into account the fact that the reaction in materials pushed out by flow to the original paper.[58] In contrast, the reaction is accelerated in the diffusion-limited regime (broken lines in Fig. 15**b**), because the reaction rate is proportional to the reactant volume fraction gradient, see eq. (4) (Fig. 16**b**). It may be understood as mixing of reactants by applied mechanical stress, but is somewhat different from conventional sense. Mechanical mixing is the increase of interfacial area between two phases by flow driven by applied mechanical stress. However, in our theory, the interfacial areas between the product-rich and reactant solid phases is fixed because of the rigid body assumption of reactant solids – only the thickness $h(t)$ of the product-rich phase changes. The extension by taking into account the elastic deformation and/or plastic flow in reactant solid phases is necessary to analyze the mixing by increasing interfacial areas.

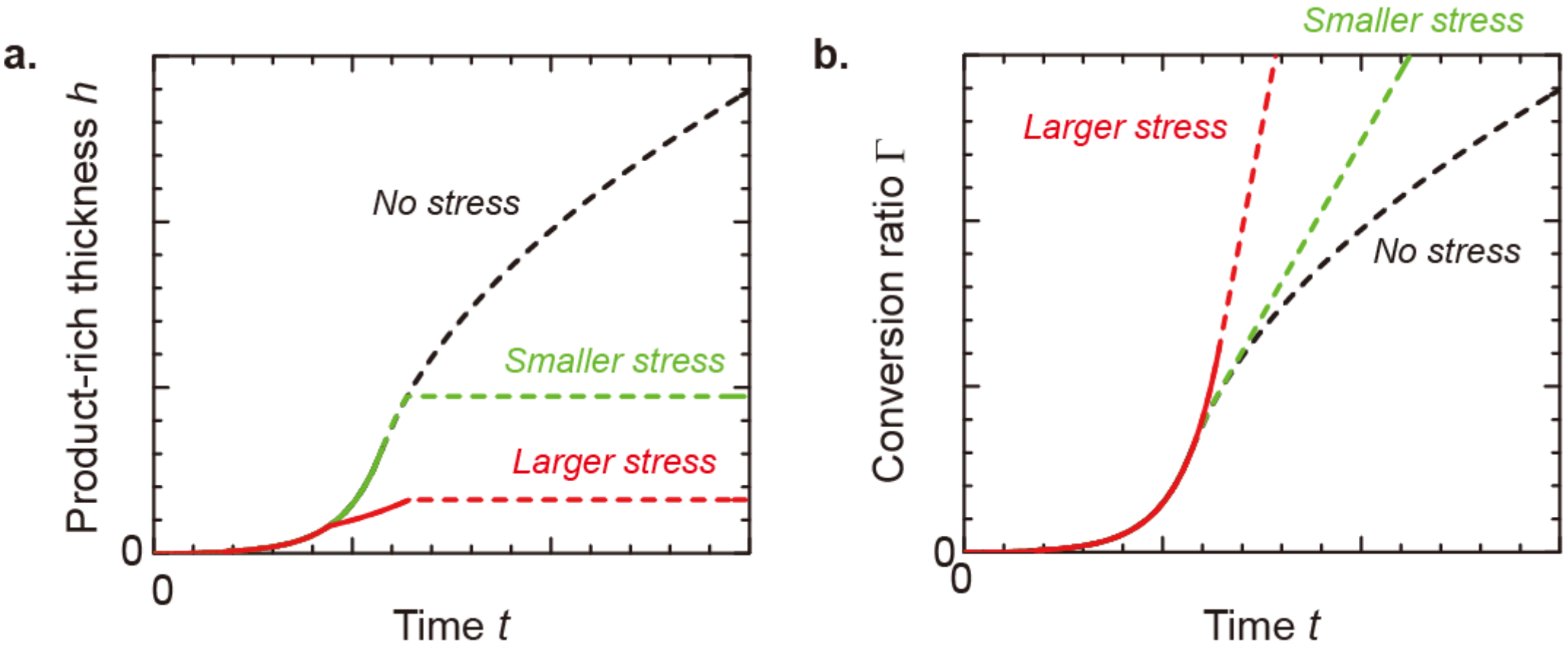

**Figure 15** The thickness $h$ of the product-rich phase and conversion ratio $\Gamma$ vs time $t$. The thickness $h$ and conversion ratio $\Gamma$ for no, smaller, and larger mechanical stresses are shown by the black, light green, and red lines, respectively. The local reaction-limited and diffusion-limited regimes are indicated by the solid and broken lines. The kinetics at the reaction termination (product period) was omitted.

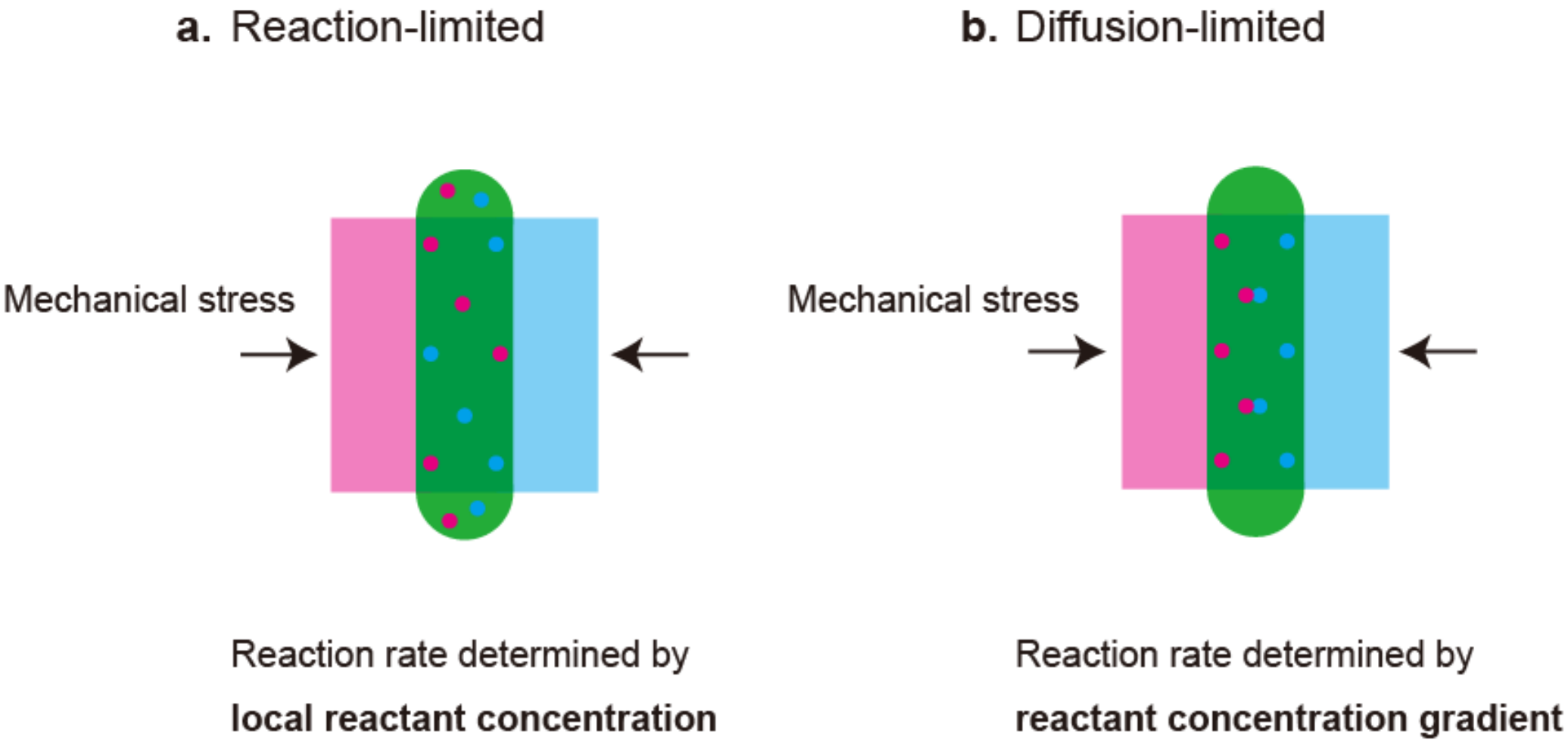

**Figure 16** Mechanism of the reaction acceleration by flow driven by applied mechanical stress.

## 4.3 Crossover of regimes in kinetics of mechanochemical reactions

The flow driven by applied mechanical stress is relevant to cases in which the diffusion length is smaller than the initial thickness of the reactant solids, $\lambda_{\mathrm{d}} < L_0$, where the rate-limiting regime is reaction in the short time scales and is diffusion in long time scales, see sec.3.4. The speed $V(t)\,(\propto h^3(t))$ of the thickness decrease is small for short time scales, at which $h(t) \approx 0$ (zero-stress regime). In such time scale, the flow driven by applied mechanical stress is not significant and our discussion in sec. 3 is still effective. In long time scales, the thickness increase by reaction is balanced to the thickness decrease by the flow, $S(t)/(1 - \psi_{\mathrm{A1}} - \psi_{\mathrm{B1}}) \approx V(t)$ (Newtonian regime). In general, the crossover of the rate-limiting regimes and the crossover of the mechanical regimes occurs at different thicknesses, $h_{\mathrm{c}}$ and $h_{\mathrm{f}}$, of the product-rich phase. The kinetics of mechanochemical reactions can be understood based on these thicknesses (Fig. 17).[59]

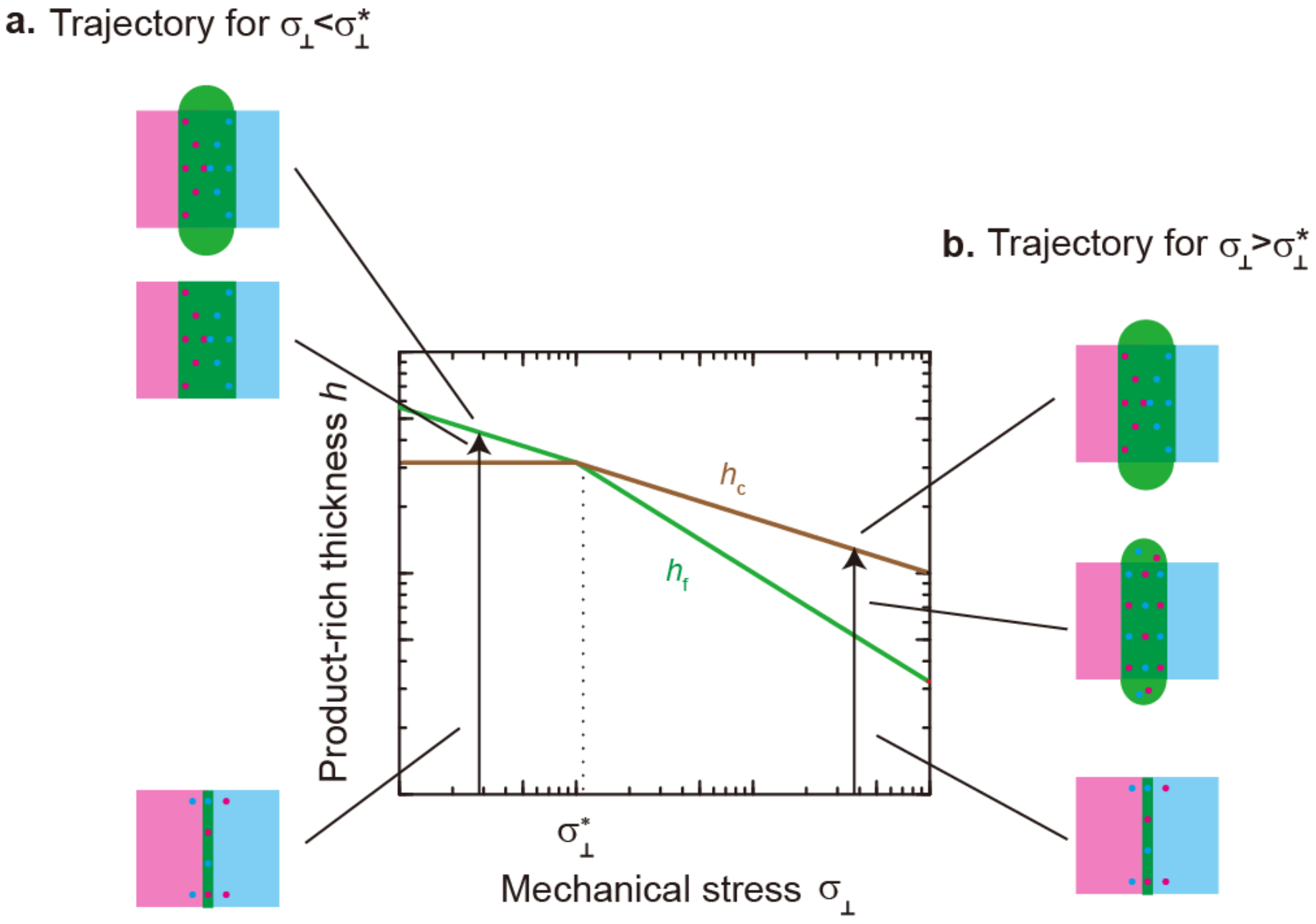

**Figure 17** Regime diagram with respect to the thickness $h$ of the product-rich phase and applied mechanical stress $\sigma_\perp$ (double logarithm). The crossover thicknesses, $h_{\mathrm{c}}$ and $h_{\mathrm{f}}$, with respect to the rate-limiting process and stress regimes are shown by the brown and green lines, respectively. The rate-limiting process is reaction for $h < h_{\mathrm{c}}$ and diffusion for $h > h_{\mathrm{c}}$. The flow driven by applied mechanical stress is negligible for $h < h_{\mathrm{f}}$ and significant for $h > h_{\mathrm{f}}$. Examples of trajectories for $\sigma_\perp < \sigma_\perp^*$ and $\sigma_\perp > \sigma_\perp^*$ are shown in **a** and **b**.

When the magnitude of applied stress is smaller than a threshold value, $\sigma_\perp < \sigma_\perp^*$, the crossover of reaction-limited regimes occurs at a smaller thickness $h(t)$ of the product-rich phase than the crossover of mechanical regimes (Fig. 17**a**). The thickness at the crossover of reaction-limited regimes is given by eq. (11) because the flow is not significant at the crossover. The thickness of the product-rich phase increases over time in the zero-stress regime, $h(t) < h_{\mathrm{f}}$, and becomes constant, $h(t) = h_{\mathrm{f}}$, for longer time scales than the crossover of mechanical regimes because of the balance between reaction and flow (light green line in Fig. 16**a**). When the magnitude of applied stress is larger than the threshold, $\sigma_{\perp} > \sigma_{\perp}^{*}$, the crossover of mechanical regimes occurs at a smaller thickness $h(t)$ than the crossover of reaction-limited regimes (Fig. 17**b**). In the Newton/reaction-limited regime, the thickness $h(t)$ decreases with increasing applied mechanical stress, while the reaction kinetics does not depend on it (solid light green and red lines in Fig. 16**a**). The thickness becomes constant, $h(t) = h_{\mathrm{c}}$, for longer time scales than the crossover of reaction-limited regime (broken red lines in Fig. 16**a**).

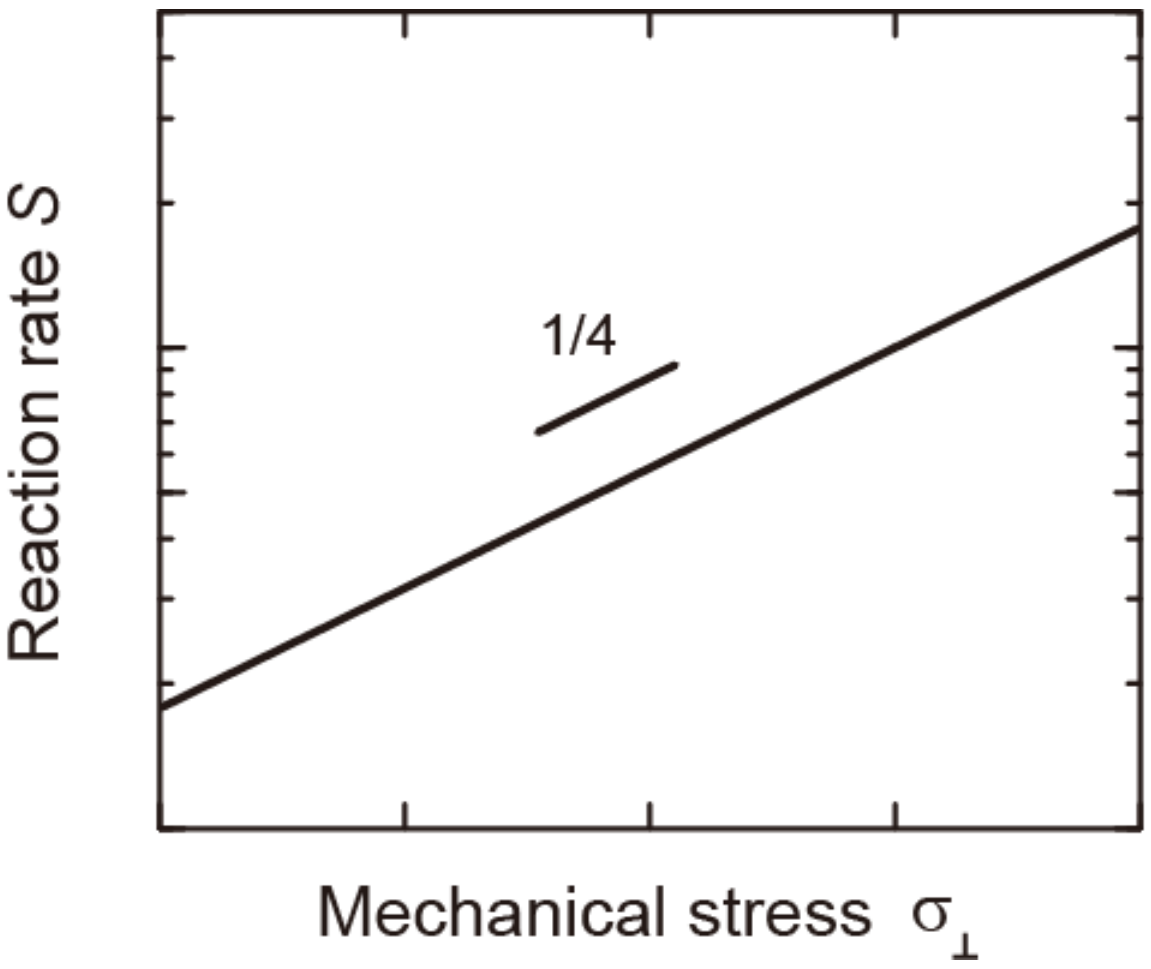

**Figure 18** Reaction rate $S$ vs mechanical stress $\sigma_{\perp}$ in the Newton/diffusion-limited regime (double logarithm).

The reaction kinetics depends on applied mechanical stress only in the Newton/diffusion-limited regime for any values of the magnitudes of applied mechanical stress $\sigma_{\perp}$. The reaction rate is constant over time in this regime. The reaction rate has a power law dependence on the magnitude of applied mechanical stress with an exponent 1/4 (Fig. 18). This exponent does not depend on materials and kinetic constants as far as the product-rich phase is Newtonian. At a first glance, one may think that this theory has a distance from mechanochemistry experiments because of the simplifying assumptions, such as static and normal applied mechanical stress, Newtonian product-rich phase, and isothermal systems. However, it provides insights and ideas to understand mechanochemical reactions and can be extended to more experimentally closer cases by taking into account additional features of the system.

# 5. Discussion

## 5.1 Integration of reaction kinetics and rheology

We have integrated rheology to reaction kinetics to develop a kinetic theory of mechanochemical reactions by ball-milling at the interfacial length scale. Thus far, we have studied cases in which the product-rich phase is a Newtonian fluid and it is somewhat consistent with some experiments that show liquid-like mixture of reactants and product. The applied mechanical stress drives flow in the product-rich phase and accelerates mechanochemical reactions by enhancing the mixing of reactant molecules because of the liquid nature of the product-rich phase. The mechanical stress applied to liquids relaxes immediately and does not decrease the activation energy of reaction by deforming molecules. In contrast, the mechanical stress applied to solids deforms molecules to decrease the activation energy, but does not drive flow.

Materials often studied in rheology have both aspects of liquids and solids. For example, a plastic material, such as tooth pastes, does not flow, like solids, with applied stress smaller than the yield stress, and it flows, like liquids, with larger applied stress.[62] A viscoelastic material, such as chewing gums, does not flow, like solids, in the short time scales and flow, like liquids, in the long time scales.[63] Can one enhance reactivity by both mixing of reactants and decreasing the activation energy by adjusting the rheological properties of the product-rich phase (and/or reactant solids)? What is the molecular design of reactants and products to realize it? In some cases, additives can dramatically change the mechanical properties of materials. Can one design chemically inactive additives that accelerate mechanochemical reactions by controlling the rheology of the product-rich phase and/or reactant solids? Such additives are one type of mechanocatalysts.[64] Indeed, in some cases, a small volume of solvent is added to the system to enhance the reactivity.[65] One possible mechanism is that the solvent act as a plasticizer for the product-rich phase.[57,58] The insight provided by the integration of reaction kinetics and rheology may open a new avenue of mechanochemistry research.

## 5.2 Bridging micro and macroscopic aspects of mechanochemical reactions

Our approach to focus on the dynamics of molecules at the interfacial length scales is effective for cases in which reactant solids are fractured to the maximal extent by ball-milling in the time scales shorter than chemical reaction. Our theory is thus best tested on experiments, with which the reaction kinetics does not change with pre-milling of reactant solids.[20,52] The particle size, $L_0$ and $r_0$, is determined by the particle dynamics in the short time scale, while it is not straightforward to experimentally measure the magnitude of applied mechanical stresses, $\sigma_{\parallel}$ and $\sigma_{\perp}$. These parameters may be estimated by implementing the fracture and our theory to DEM simulations. Modeling the reaction mixture (so-called snow ball) as a composite of reactant solids in product-rich phase is an approach to bridge the macroscopic dynamics of snow balls and the kinetics of mechanochemical reactions, although the information of initial particle size is still necessary.

DFT-based quantum chemical calculations predict the activation free energy, which is a key parameter to calculate the kinetic constant $k$ via the transition state theory (or its extension). If the product-rich phase is a liquid, the kinetic constant does not dependent on applied mechanical stress because of its immediate relaxation. In contrast, if the product-rich phase is a solid, applied mechanical stress deforms molecules and changes the activation energy of reaction. The relationship between the kinetic constant and applied force has been extensively studied in the context of polymer mechanochemistry.[35-38] However, our understanding of the relationship between the activation free energy and applied stress for mechanochemical reactions between small molecules in the ball-milling condition is limited.

## 5.3 Much to learn from polymer mechanochemistry

The mechanochemistry described in this article mainly uses force for mixing solid small molecules, whereas polymer mechanochemistry is another type of mechanochemistry where force is used to stretch molecules embedded within polymer chains. In polymer mechanochemistry, stress-responsive polymers are often prepared by including force-responsive chemical groups, called mechanophores, that can rupture in response to applied mechanical force.[67,68] One method for applying force to polymers is to macroscopically deform polymer networks. Polymer networks are prepared by chemically crosslinking polymers or by polymerizing monomers and crosslinkers at the same time by free radical polymerization.[66] Polymer networks containing solvent are called gels, while those without solvent are called elastomers or rubbers. Double-network (DN) gels, produced by synthesizing a (second) network by polymerizing monomers and crosslinkers in an already produced (first) network,[69] are a useful system for such a kind of polymer mechanochemistry.[70-72] Tough DN gels are typically realized when the first network is rigid and brittle, while the second network is soft and ductile, because of the fracture of polymers in the first network (sacrificial bonds).[73,74] Stretching of a DN gel produces mechanoradicals by breaking the brittle first network while the integrity is still supported by the second network. Free radical polymerization starts from the mechanoradicals to produce a new polymer network by feeding monomers and crosslinkers to the system. This forms the basis of a variety of designs of functional polymer gels, including reactive strand extension,[70] self-strengthening DN gels,[71] and DN gel morphogenesis.[72] Polymers are also introduced in mechanochemical reactions by ball-milling as initiators of radical reactions.[75] Other common methods for polymer mechanochemistry include irradiating polymer solutions with ultrasound[76] and stretching single polymer chains using an atomic force microscope.[77] Although polymer mechanochemistry is an actively studied area, we here avoid an exhaustive review.

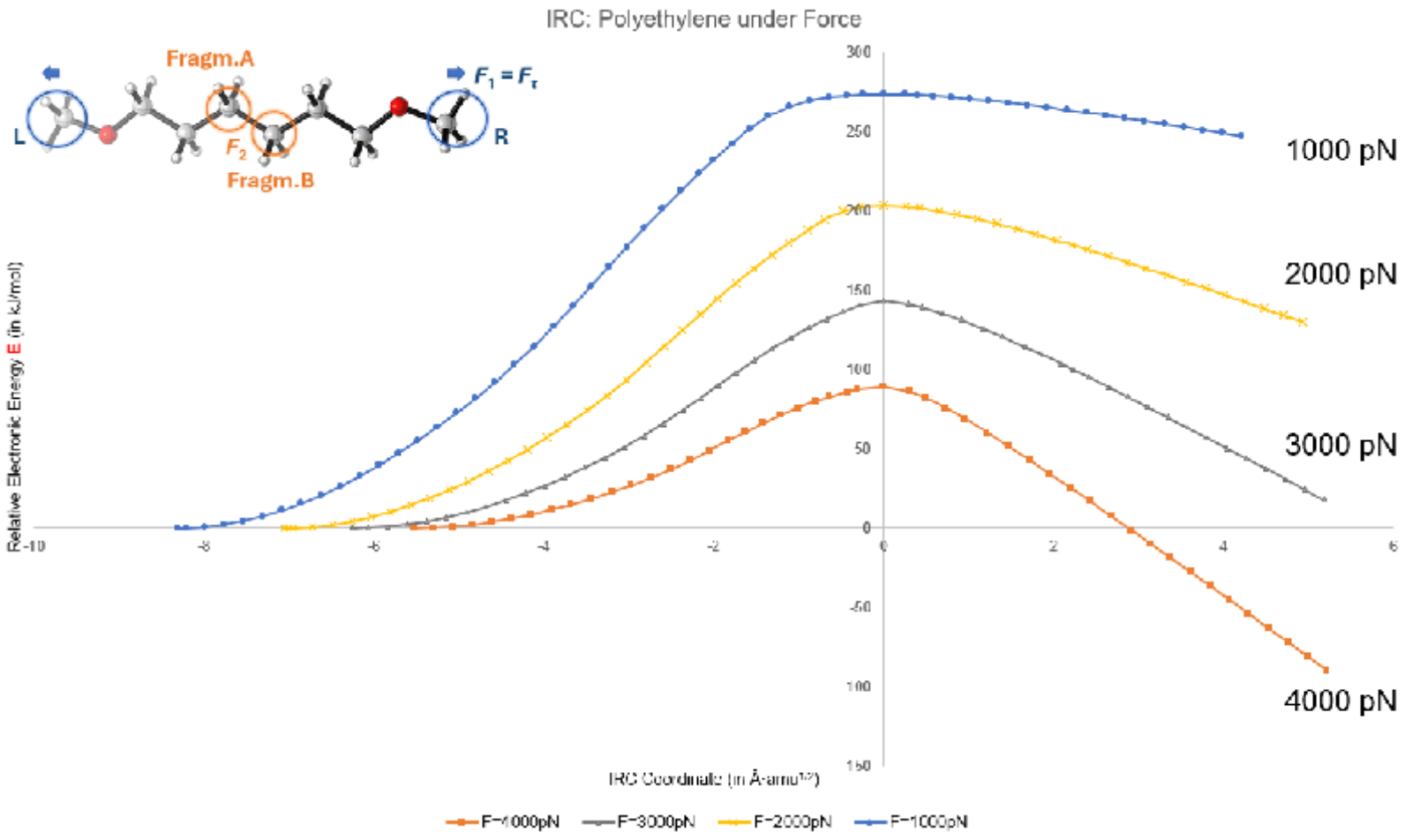

**Figure 19** Intrinsic reaction coordinate of polyethylene bond breaking reaction by applied force as calculated by using EX-AFIR.[38]

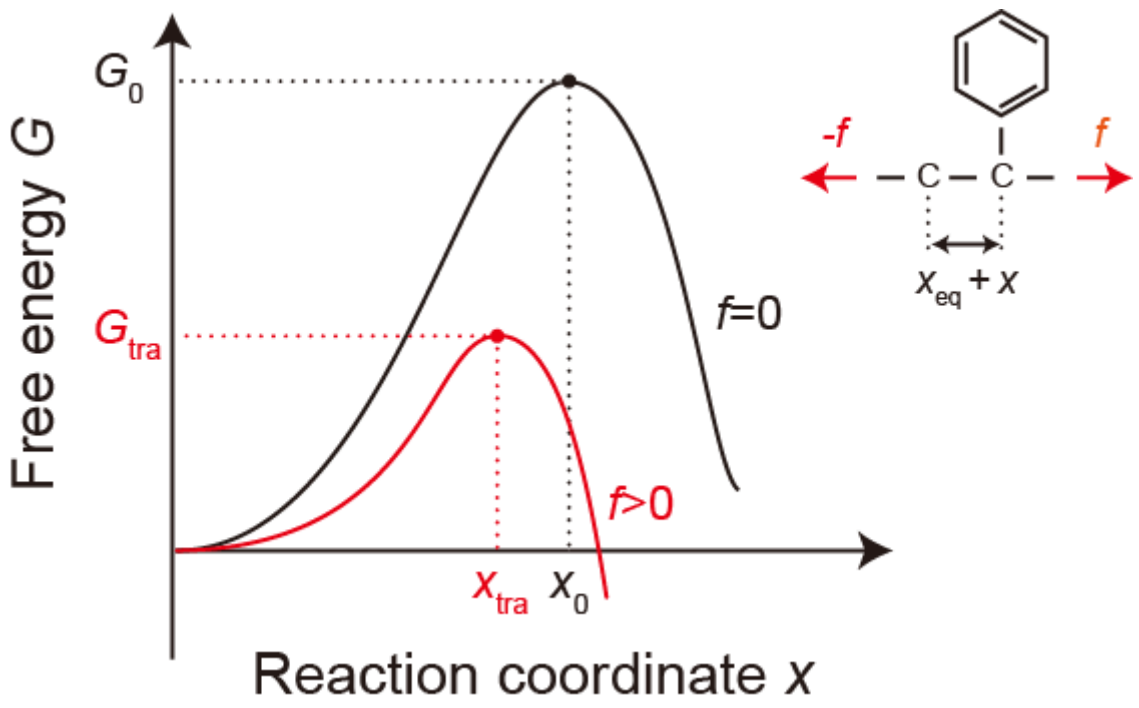

**Figure 20** Free energy $G$ vs reaction coordinate $x$ with (orange) and without (black) tensile force $f$. The reaction coordinate $x$ here is the displacement of atoms from the equilibrium positions $x_{\mathrm{eq}}$. The reaction coordinate and free energy at the transition state are $x_0$ and $G_0$ without tensile force, $f = 0$, and change to $x_{\mathrm{tra}}$ and $G_{\mathrm{tra}}$ by applied tensile force $f$ (see also eq. (27) and the discussion above it).

The key process of polymer mechanochemistry is the fracture of polymers stretched by the transition state. We have developed a computational technique – EX-AFIR that predicts the reduction of the activation energy by applied tensile stress.[38] This approach uses two types of forces – physical and artificial forces ($F_1$ and $F_2$ in the Fig. 19) to calculate a free energy profile with applied force. The reduced activation energy can be fitted by the quadratic function of applied tensile stress and explained by using Marcus theory.[38] We here show a simpler interpretation. At the vicinity of the transition state, the free energy $G$ is represented as (Fig. 20)

$$G = G_0 - \frac{1}{2}\kappa(x - x_0)^2 - fx. \tag{26}$$

The first and second terms of eq. (26) represents the free energy around the transition state without applied tensile force and the third term is the work done by the tensile stress. $G_0$, $x_0$, and $\kappa$ are the activation free energy, position, and the Hessian principle value at the transition state without applied tensile force, $f = 0$. $f$ is the tensile force and $x$ is the displacement of atoms or functional groups, to which the tensile force is applied. With applied tensile force $f$, the transition state shift to $x_{\mathrm{tra}} = x_0 - f/\kappa$ and the activation free energy $G_{\mathrm{tra}}$ at the transition state is represented as[38]

$$G_{\mathrm{tra}} = G_0 + \frac{f^2}{2\kappa} - f x_0. \tag{27}$$

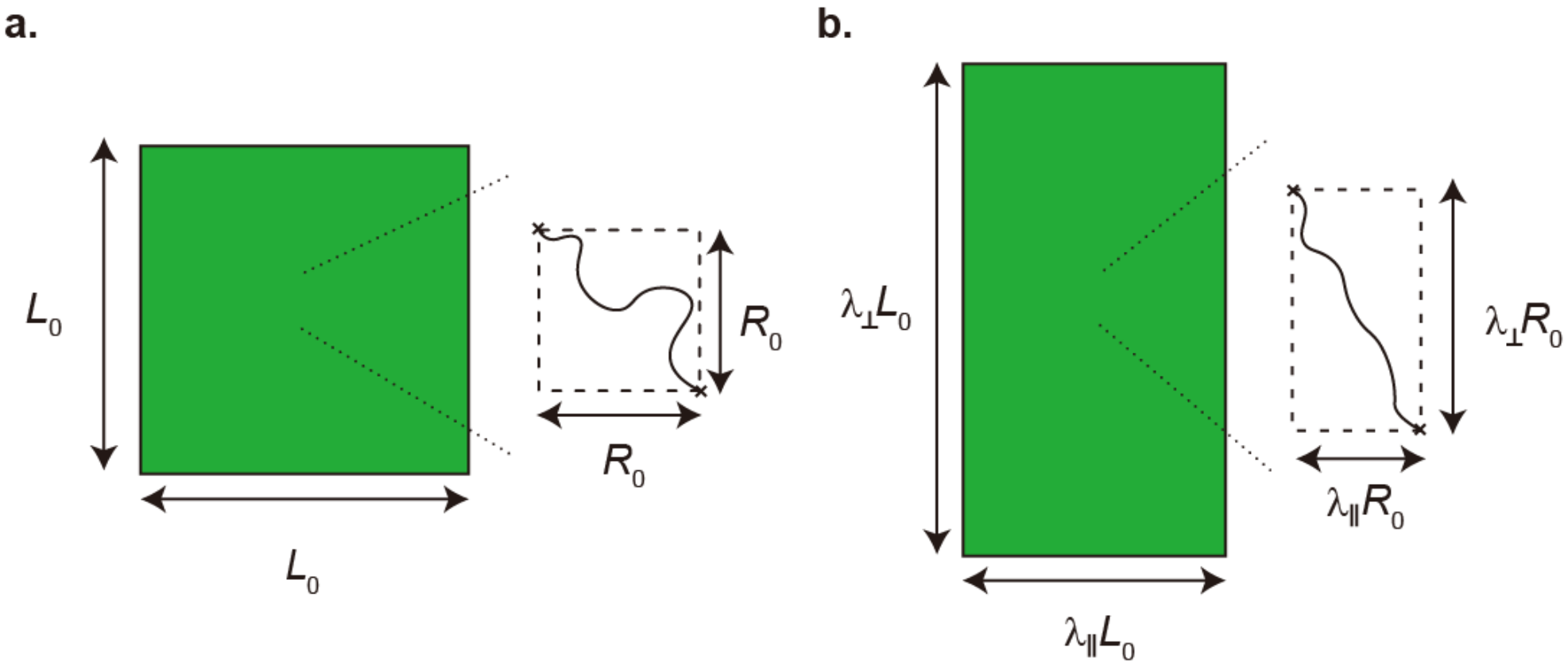

**Figure 21** The affine deformation of coiled polymers in network. A polymer network (filled by green) is stretched by $\lambda_\perp$ and $\lambda_\parallel$ in the normal and parallel directions, respectively (**a** to **b**). With the affine deformation, crosslinks (shown by x) are displaced in a similar manner to the macroscopic deformation of the network.

Most importantly, a polymer network is a solid and, thereby, tensile force is applied to stretch polymers in the network. Subchains between neighboring crosslinks are called network strands.[78] The simplest approximation often used in the mechanics of polymer network is the affine deformation, with which each network strand is stretched with the same ratio as the macroscopic deformation of the network (Fig. 21).[54,78,79] The polymer entanglement deviates network deformation from affine, but the relationship between the deformation of an entangled network and the stretching of chains composing the network has been formulated by analyzing its internal structure (non-affine tube model).[79] The affine approximation is effective for cases, in which crosslinking is random and uniform.

Stretched network strands generate force, or more precisely, force dipole, which is a pair of forces, $f$ and $-f$, of the same magnitude and opposite direction, separated by the distance $d$ (Fig. 22**a**). The magnitude of the force dipole is represented as

$$p = fd. \tag{28}$$

Force dipoles have the unit of energy, [N m] = [J]. The mechanical stress generated in the network is represented as

$$\sigma = np, \tag{29}$$

where $n$ is the number of force dipoles per unit volume and has the unit of [$m^{-3}$] (Fig. 21**b**). Eq. (29) is the general relationship that bridges macroscopic mechanical stress $\sigma$ and microscopic force dipoles $p$.

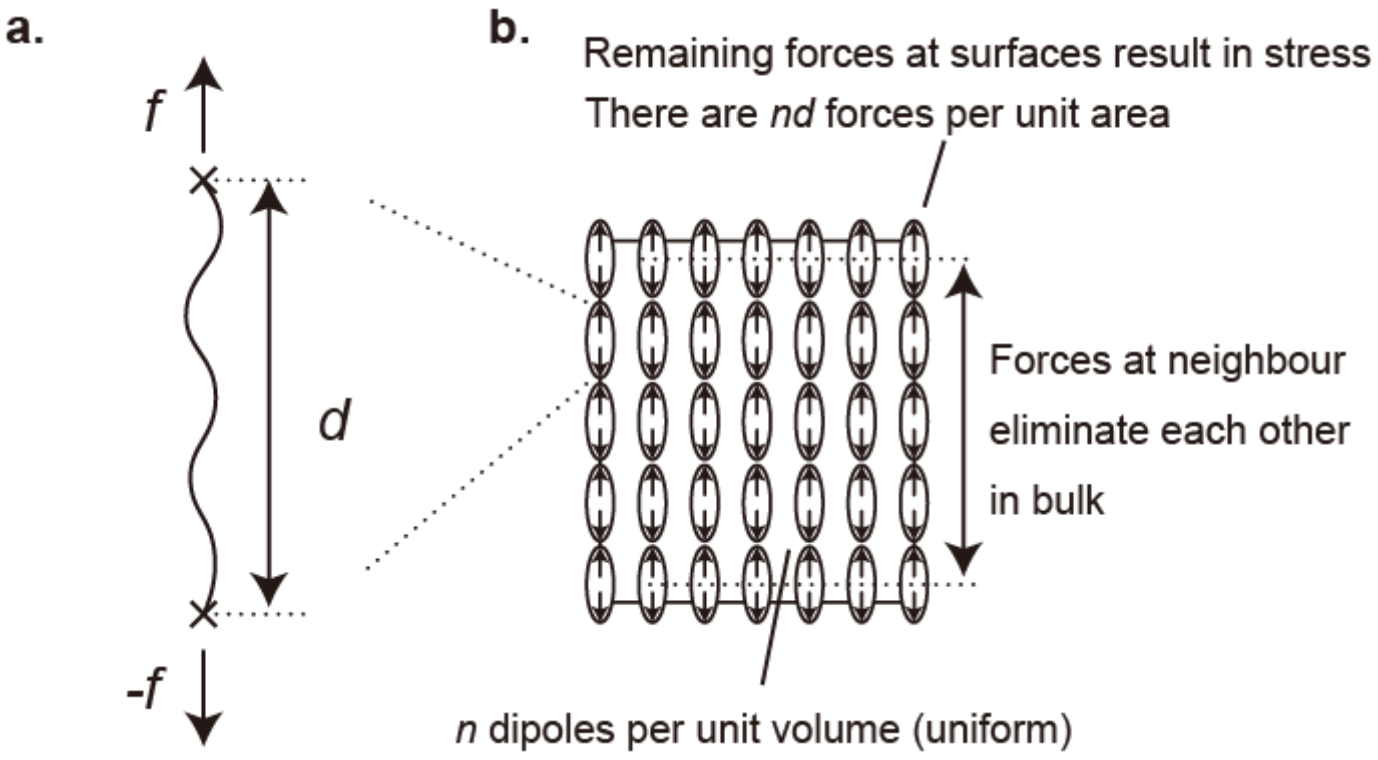

**Figure 22** Force dipoles (**a**) result in the mechanical stress generated in materials (**b**).

Eq. (29) and affine deformation is effective for completely ordered or completely random systems in any length scales, such as single crystals and amorphous solids (glasses). It is the first approximation to study the relationship between the activation free energy of reaction between small molecules and applied mechanical stress for the mechanochemical reactions in solid product-rich phase.

## 5.4 Missing elements

In our theory, we have used a couple of simplifying assumptions to focus on the condensed matter nature of the system and the integration between reaction kinetics and rheology. With these assumptions, we have neglected some of the features of mechanochemical reactions and should be taken into account in the future research.

First, applied mechanical stress is static, although the mechanical stress applied during ball-milling is time dependent (Fig. 23**a**). The time dependence is important for cases in which the product-rich phase is viscoelastic and cases in which the heat generated by the dissipation of mechanical energy accelerates reaction, as pointed out by Hutchings et al.[20] Indeed, our theory cannot explain the fact that the reaction rate in the mechanochemical condition is much larger than that in a solution, even when we take into account the difference in the reactant concentration between these systems, probably because this theory assumes isothermal systems. The dissipation probably results from the viscosity of product-rich phase and thus can be studied by extending our theory, which included the viscosity in the kinetic theory of mechanochemical reactions for the first time. Our theory can be extended to athermal systems by taking into account heat transport.[61] Regarding to other aspects of mechanical stress, we have neglected applied shear stress and the dependence of the reactant volume fractions at the interface between the product-rich and reactant solid phases, such as $\psi_{A1}$ and $\psi_{B1}$, on applied mechanical stress. The size of reactant solids is also assumed to be smaller than the wavelength of the sound wave. These are probably not essential, but may be useful to keep in mind for quantitative comparison with experiments.

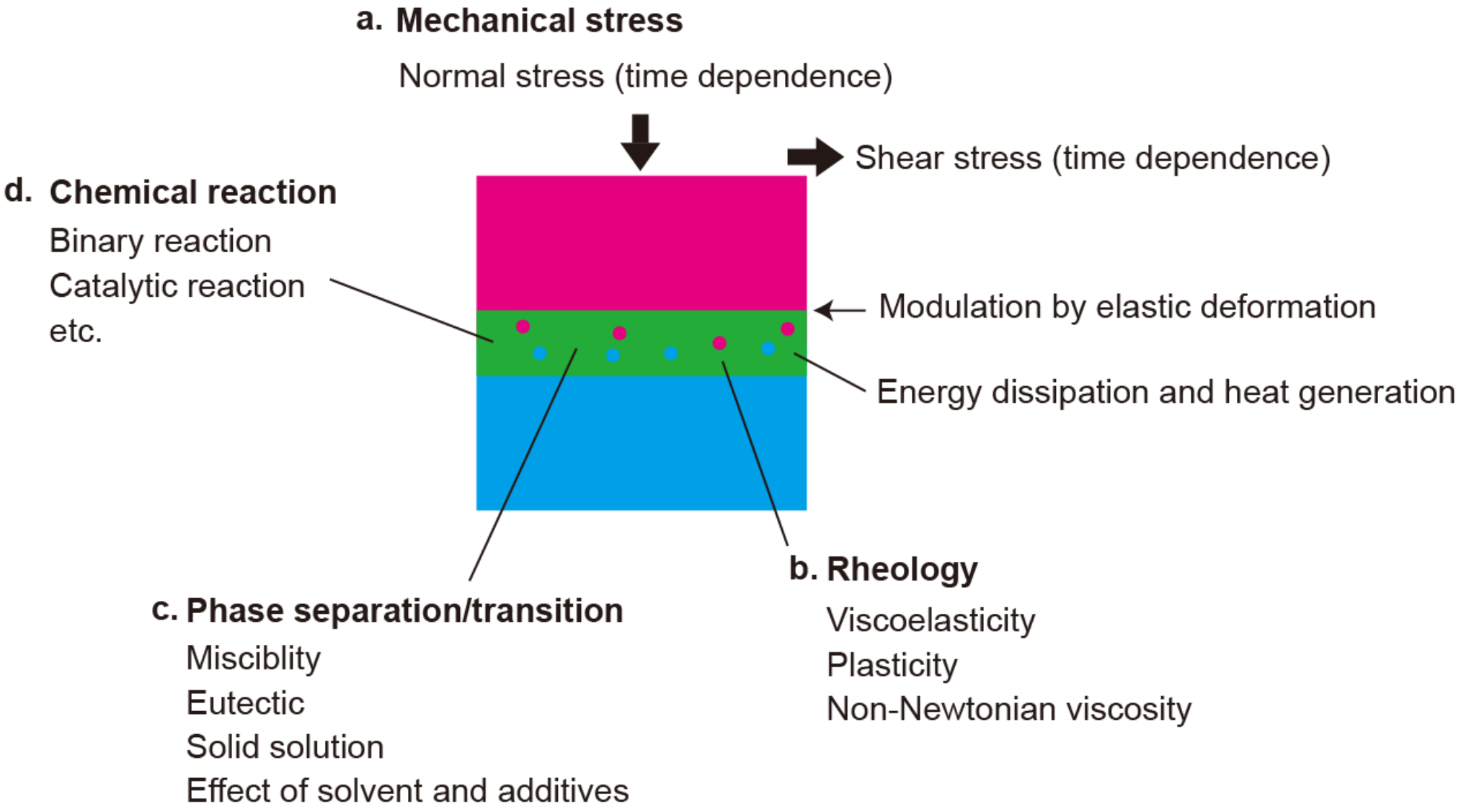

**Figure 23** Elements missing from our current theory.

Second, the product-rich phase is a Newtonian fluid (Fig. 23**b**). This theory was indeed extended to cases in which the product-rich phase shows non-Newtonian viscosity, such as shear thinning (pseudo-plastic) and/or shear thickening (dilatant) fluids.[59] The contributions of other rheological properties, such as viscoelasticity and plasticity, to the reaction kinetics remain to be elucidated. Such rheological properties can be taken into account in an extension of our theory by solving eq. (23) with corresponding constitutive equations. It is important to experimentally characterize the rheology of the mixture of reactant and product to find the relationship between rheology and reaction kinetics. In some cases, a small volume of solvent is included to enhance the reactivity. The solvent can be taken into account in an extension of our theory via the osmotic pressure $\Pi$ in eq. (2). Experimentally, it is of interest to measure the rheology and reactivity by changing the volume of added solvent, especially for the cases of solvents that increase the viscosity of the reaction mixture.

Third, reactants and products are immiscible (Fig. 23**c**). In general, the two reactants and/or reactants and products can be solid solutions or form eutectic. Indeed, alloys are produced by ball-milling in inorganic chemistry (mechanical alloying).[80-82] Our theory can be extended to such cases by taking into account relevant interactions to the osmotic pressure in eq. (2). Experimentally characterizing the phase diagram of the reaction mixture is also important to quantitatively test our theory. Ardila-Fierro et al. performed *in situ* measurements on the kinetics of mechanochemical reactions of benzil-benzilic acid rearrangement to find that ~ 90% of the reactant was changed to product in a moment less than experimental time resolution after the induction time.[52] Interestingly, pre-milling of reactants did not change the induction time and potassium hydroxide more than stoichiometric ratio is necessary to derive mechanochemical reaction. Similar jump of conversion ratio was observed from the glycine-oxalic acid dihydrate system.[83] The jump of physical quantities is a hallmark of phase transition. The formation of eutectic and/or solid-solid phase transitions by applied mechanical stress may be involved in the jumps of conversion ratio, analogous to the case of mechanical alloying.[80-82]

Fourth, we have considered a simple binary reaction, $\mathrm{A} + \mathrm{B} \rightarrow \mathrm{AB}$ (Fig. 23**d**). Experimentally, the kinetics of other types of reactions, such as multimerization[47] and ternary catalytic reaction,[84] has been studied. Because only a compound and its multimers are involved in the multimerization reaction, mixing is probably not involved in this reaction. Such system may be useful to study the dependence of the activation energy on applied mechanical stress. Extending our theory to ternary catalytic reaction will expand the applicability of our theory to wide variety of chemical reactions.

## 5.5 Mechanochemistry as interdisciplinary science

We think that mechanochemical organic synthesis by ball-milling is interesting because it is very different from the conventional solution-based reaction and thus many new scientific discoveries are expected. Conventional theoretical chemistry assumes the situation of solution-based reactions. Ideas from other disciplines, which at first glance seem not relevant to organic chemistry, may provide key insights. Indeed, our project started when we noticed that there is a common essence between mechanochemical reactions and the assembly of membraneless organelles in cell nucleus,[85] during a research to understand the difference of reactivity between solid and liquid reactants.[86] The Buttler-Volmer and Nernst-Planck equations, which explain how applied electric voltage drives electrochemical reactions, are developed by integrating electrostatics with the kinetic theory of chemical reactions. Likewise, we have developed the theory of mechanochemical reaction by integrating rheology – the mechanics of materials, with the kinetic theory of chemical reactions.

Other relevant systems include the kneading and molding of composite materials,[87] analogous to the mechanical agitation of snow ball, and the AFM experiments on the energetic of protein folding in early 2000s[88], analogous to AFM polymer mechanochemistry. In this Perspective, we have discussed the condensed matter and rheological aspects of mechanochemical reactions by ball-milling, which are outcomes of the interdisciplinary fusion research between organic chemists and rheologists. We have employed the bottom-up approach of classical theoretical physics, starting from a simple model and extend it to more complex cases. The top-down approach by using computer simulations and AI-based predictions is also useful.[15] We believe that interdisciplinary fusion researches will continue to be a powerful approach to elucidate the physical chemistry of mechanochemical reaction by ball-milling.

## ACKNOWLEDGEMENT

This work was supported by JSPS KAKENHI Grant Number 24H00453 (K.K.), 24H01832 (K.K.), 24H01050 (K.K.), 25K24789 (T.N.), 25K24507 (J.G.), 22K18333 (H.I.), 22H00318 (H.I.), by JST CREST Grant Number JPMJCR19R1 (H.I.), and by JST FORREST Grant Number JPMJFR201I (K.K.), JPMJFR221X (T.N.). The Institute for Chemical Reaction Design and Discovery (ICReDD), which has been established by the World Premier International Research Initiative (WPI), MEXT, Japan.